\documentclass[a4paper,fleqn,final]{cas-dc}

\usepackage{etoolbox}
\usepackage{xspace}
\usepackage{xcolor} 
\usepackage[numbers,sort&compress]{natbib}
\usepackage{graphicx}
\usepackage{float}
\usepackage{enumitem}
\usepackage{amsmath}
\usepackage{doi}

\usepackage{subcaption}
\usepackage[version=4]{mhchem}
\usepackage{placeins}

\hypersetup{
  colorlinks=true,
  citecolor=[rgb]{0,0,0.933}, 
  linkcolor=Black,
  urlcolor=[rgb]{0,0,0.933},
}
\makeatother

\begin{document}
\let\WriteBookmarks\relax
\def\floatpagepagefraction{1}
\def\textpagefraction{.001}

\shorttitle{ }

\shortauthors{G. Cancho-Pérez and G. Pérez-Callejo}

\title [mode = title]{Review on advances in controlled nuclear fusion}                      



\author[1]{Gabriel Cancho-Pérez}



\affiliation[1]{organization={Departamento de Física Teórica, Atómica y Óptica, Universidad de Valladolid},
    city={47011 Valladolid},
    country={Spain}}

\author[1]{Gabriel Pérez-Callejo}



\fntext[fn1]{\href{https://orcid.org/0009-0003-6989-8373}{Gabriel Cancho-Pérez}}
\fntext[fn2]{\href{https://orcid.org/0000-0003-3719-2352}{Gabriel Pérez-Callejo}}

\begin{abstract}
Nations and societies require increasingly more energy to sustain their development and welfare, making fusion energy the ultimate solution to this growing demand and offering an environmentally respectful alternative to non-renewable resources. Since the 1950s, interest in achieving controlled nuclear fusion has been on the rise but the point at which it becomes viable and commercially practical as an energy source has not been reached yet. Against this background, this work provides a complete and multidisciplinary review of controlled nuclear fusion, ranging from its fundamental physical principles and main confinement approaches to reactor concepts and future prospects. Particular attention is given to both providing a clear framework for newcomers and discussing less commonly addressed topics of interest to those familiar with fusion research, such as hybrid fusion–fission concepts and emerging technological advances. Throughout the review, the social, economic, and political context shaping the development of controlled nuclear fusion is also considered, together with the potential societal implications of its future commercialisation.
\vspace{-12pt}
\end{abstract}



\maketitle

\section{Introduction}
\label{sec1}

Nuclear fusion represents one of the most promising approaches to achieving large-scale sustainable energy production in the future. By replicating the fundamental processes that power stars, fusion has the potential to provide a nearly limitless source of clean energy with minimal environmental impact. The appeal of fusion energy lies not only in its abundance and low greenhouse gas emissions but also in the possibility of generating power without the long-lived radioactive waste associated with fission reactors. Given the increasing global demand for energy and the urgent need to address climate change, the pursuit of controlled nuclear fusion has become a central focus of scientific research and technological development. Understanding the evolution of fusion energy thus requires exploration of its scientific roots and the pioneering research efforts that laid the foundation for this field.
\\

The origins of nuclear fusion research date back to the first third of the $\mathrm{20}^{\mathrm{th}}$ century. In 1920, before the discovery of the neutron, Arthur Eddington was the first to suggest that the energy produced by stars originated from the nuclear fusion of hydrogen and helium \cite{eddington1988internal}. The first experimental studies on nuclear fusion were conducted in the early 1930s at the Cavendish Laboratory, where Ernest Rutherford and Mark Oliphant obtained tritium and helium-3 through nuclear reactions induced by neutron bombardment of deuterons \cite{oliphant1934transmutation}. This experimental progress was followed by a deeper understanding of stellar fusion mechanisms, exemplified by Hans Bethe’s 1938 description of the process through which hydrogen nuclei fuse into helium in stars, accompanied by the release of energy \cite{bethe1939energy}. Later that same year, Otto Hahn and his assistant Fritz Strassmann discovered the fission process, as theoretically proposed by Lise Meitner \cite{hahn1939concerning}.
\\

Although fusion had been discovered earlier, it was fission that first reached practical and theoretical maturity in the years that followed due to its relevance in the development of atomic bombs during World War II. As military interest in nuclear technologies continued, attention soon returned to fusion for its potential in weaponry. Military applications of nuclear fusion soon emerged, with Edward Teller in 1942 proposing the development of the hydrogen bomb and exploring its feasibility alongside Robert Oppenheimer, Hans Bethe and others \cite{bethe1982comments}. This effort culminated in the successful detonation of Ivy Mike, the first fusion bomb, on $\mathrm{31}^{\mathrm{st}}$ October 1952. This marked the beginning of a new era in the nuclear arms race, as superpowers rapidly expanded their arsenals of thermonuclear weapons in the context of the Cold War. The escalation reached its peak during the 1962 Cuban Missile Crisis, after which tensions subsided through arms control treaties that continue to shape policy to this day.
\\

\begin{figure}[pos=!htbp]  
    \centering    \includegraphics[width=\columnwidth]{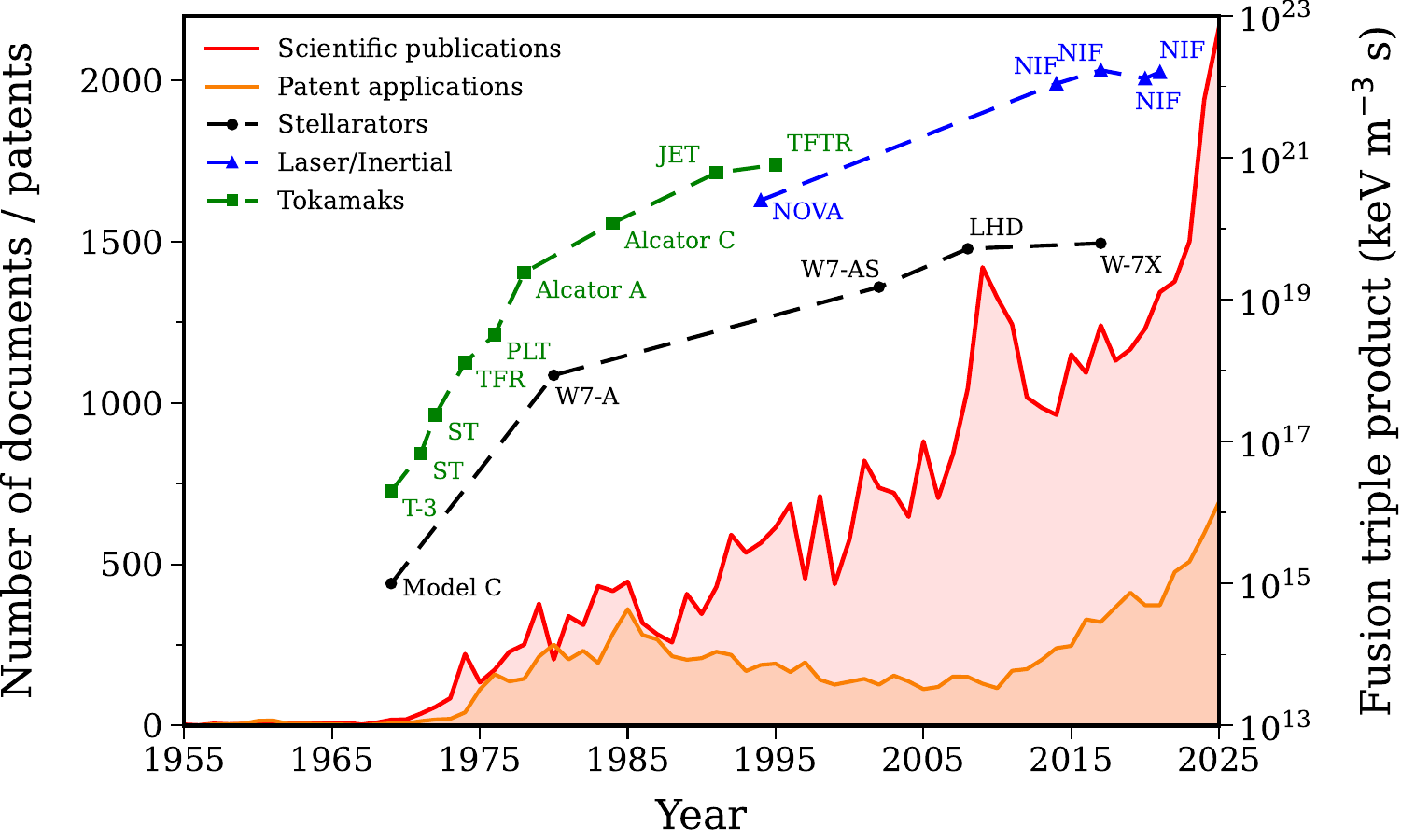}
    \vspace{-15 pt}
    \caption{Annual scientific publications and patent applications in the field of nuclear fusion from 1955 to 2025, alongside the progression of the fusion triple product achieved by key experimental devices across different configurations. Publication data was retrieved from the Scopus database \cite{Scopus} using \textit{nuclear fusion}, \textit{fusion energy}, \textit{fusion plasma} and \textit{fusion reactor} as search terms, while patent applications were extracted from the WIPO PATENTSCOPE database \cite{Wipo} using the International Patent Classification code \textit{G21B}, which specifically designates nuclear fusion reactors. Triple product values represent relevant experimental milestones compiled from \cite{continuingprogress}.}
    \label{Fig1}
\end{figure}

In parallel, nuclear fusion began to be considered as a potential energy source in the 1950s. The first tokamak concept was developed by the Soviet scientists Andrei Sakharov and Igor Tamm, with the first device completed in 1958. Earlier, in 1955, John David Lawson formulated the criteria that a thermonuclear reactor must meet to produce energy \cite{lawson1807some}. In 1972 John Nuckolls proposed laser fusion for the first time \cite{nuckolls1972laser}, and together with other experiments and theoretical developments in the field, this paved the way for further advancements. Since then, interest in achieving controlled fusion has grown steadily, accompanied by a marked increase in scientific activity \cite{sadik2024back} and technological development, as shown by the rising number of scientific publications and patent applications. At the same time, the performance of fusion reactors has improved rapidly, with the fusion triple product —a key metric of fusion reactor efficiency— doubling approximately every 1.8 years, a rate comparable to the two-year doubling of transistor density commonly associated with Moore's law in electronics \cite{webster2003fusion}. The evolution of these indicators is shown in Fig.\ref{Fig1}.

Building on these rapid advances, since 1983, experiments have been carried out at JET (\textit{Joint European Torus}), a tokamak fusion reactor located in the United Kingdom that achieved significant milestones, the most notable being in 1997 when it produced 16 MW of fusion power \cite{keilhacker1999high}. Continuing this trajectory of progress, fusion research in the $\mathrm{21}^{\mathrm{st}}$ century has witnessed substantial breakthroughs, reflecting the scientific community’s strong commitment to achieving controlled nuclear fusion. For instance, in 2007, construction commenced on ITER (\textit{International Thermonuclear Experimental Reactor}), which aims to demonstrate the scientific and technological feasibility of magnetic confinement fusion as an energy source. Following ITER, the DEMO (\textit{DEMOnstration power plant}) project is planned as a first step toward a commercial fusion power plant. Other example of recent landmark achievements was accomplished by the \textit{National Ignition Facility} (NIF) in 2022, when it produced, for the first time, a fusion plasma energy gain greater than unity \cite{abu2024achievement}.
\\

It is thus evident that advances in nuclear fusion are intrinsically linked to sociopolitical circumstances and cannot be understood independently from their historical context. In the last years growing environmental concerns have reduced public acceptance of fossil fuels while increasing the popularity of renewable energy sources. However, major nuclear accidents —mainly those at Chernobyl in 1986 and Fukushima in 2011— have significantly shaped public perception of nuclear energy. While nuclear fission has long faced criticism over radioactive waste, nuclear fusion has also inherited a degree of public scepticism. Acceptance of fusion energy remains relatively low, with studies suggesting that misinformation and the negative connotations associated with the \textit{nuclear} term are the primary reasons for it \cite{vcabelkova2021social}.

In addition to the factors influencing public perception, the role of private companies in financing fusion projects has also become fundamental. However, the geopolitical landscape continues to exert a strong influence on the sector, with a notable example being the European Union’s current refusal \textit{to engage into further cooperation projects with Russian entities} (Mariya Gabriel, European Commissioner for Innovation, Research, Culture, Education and Youth, 2022) \cite{Mariyagabriel}, following Russia’s invasion of Ukraine in 2022.
\\

Despite the inherent challenges in achieving controlled fusion; countries, governments and related institutions are intensifying their efforts to realise it, driven by the major advantages it offers \cite{petrescu2017some}:

\begin{enumerate}[label=\roman*.]
    \item No CO$_2$ or greenhouse gas emissions: the main byproduct is helium, an inert and non-toxic gas.
    \item No risk of core meltdown: in the event of an accident the conditions necessary for fusion reactions are lost and the plasma cools down rapidly.
    \item Abundant energy: for the same mass of fuel, fusion releases four million times more energy than fossil fuels and four times more than fission.
    \item Abundance of fusion fuel: deuterium can be readily extracted from seawater, while tritium can be generated from lithium, which is likewise abundant in oceans.
    \item Non-proliferation: fissile materials such as uranium or plutonium, which could be used for nuclear weaponry, are not involved.
    \item No production of long-lived radioactive waste.
\end{enumerate}

\noindent Given these advantages and in recognition of the need for clear public communication, several stakeholders have emphasised the importance of fostering acceptance of fusion energy. As stated by Christian Ehler, member of the European Parliament (2023), \textit{it is high time for a communication on fusion, because otherwise the project (ITER) stays obscure, not well understood and complex} \cite{zubascu}.\\

Having established the historical, scientific, and sociopolitical context necessary to understand the basis of fusion research, the present article is structured as follows. Section  \ref{sec2} introduces the physical principles underlying controlled nuclear fusion, along with an overview of the two main confinement strategies: magnetic and inertial confinements. Section \ref{sec3} explores an alternative class of systems, hybrid fusion-fission reactors, which, despite their limited implementation, are gaining interest. Section \ref{sec4} builds on previous discussions to present some of the latest advances and active research lines in the field. Finally, Section \ref{sec5} outlines future directions, prospects and the potential societal impact of the successful development of controlled nuclear fusion.\\

This work is therefore intended to serve as a detailed review on nuclear fusion drawing from a diverse range of materials; including historical documents, recent publications, technical reports and interdisciplinary studies, to offer a comprehensive perspective on the current state of the field.

\section{Controlled Fusion: Plasma Confinement}
\label{sec2}
Nuclear fusion is the process in which two nuclei combine to form a heavier one. For this reaction to occur, positively charged nuclei must approach closely enough for the attractive strong nuclear force to overcome the electrostatic repulsion. The Coulomb barrier therefore constitutes the main challenge of controlled fusion, as the conditions must be extreme in order for the nuclei to acquire sufficient energy to overcome it. To do so, nuclei must approach each other to distances of only a few tens of femtometres \cite{soria2020fisica}. However, while the classical requirement of kinetic energies above the barrier would imply unrealistically high temperatures, in practice fusion occurs at lower energies owing to quantum tunneling. This mechanism is not merely a rare effect but a central feature of nuclear fusion, playing a crucial role in both stellar fusion and laboratory plasma conditions.\\  
 
The energy balance of a fusion reaction is determined by the mass difference between reactants and products, which is converted into energy according to the mass–energy equivalence relation. This energy is usually expressed as the reaction heat ($Q$) in units of MeV and can be positive or negative. In practice, $nuclear fusion$ generally refers to exoenergetic reactions ($Q > 0$) between light nuclei, since the mass difference between products and reactants is released as energy. In contrast, the fusion of heavy nuclei is endoenergetic ($Q < 0$) and therefore not relevant for energy production.  
This is a consequence of the dependence of nuclear binding energy per nucleon on nuclear mass: fusion of light nuclei and fission of heavy nuclei both lead to more stable configurations, releasing energy in the process. \\

Another key property of fusion processes is described by the fusion cross section, $\sigma(v)$, which quantifies the probability of reaction as a function of the relative velocity between the reacting nuclei. In realistic plasmas, where nuclei follow a distribution of velocities, it is convenient to define the reaction rate as the average value of the product of cross section and relative velocity, $\langle \sigma(v)\,v \rangle$. This magnitude determines how efficiently fusion reactions occur under given thermodynamic conditions.\\

\noindent Some basic nuclear fusion processes include \cite{soria2020fisica}:
\begin{alignat}{2}
{}^{1}\mathrm{H} + {}^{1}\mathrm{H} &\;\rightarrow\; {}^{2}\mathrm{H} + e^{+} + \nu_{e},  &\quad Q &= 0.42 \,\text{MeV} \\
{}^{1}\mathrm{H} + {}^{2}\mathrm{H} &\;\rightarrow\; {}^{3}\mathrm{He} + \gamma,          &\quad Q &= 5.49 \,\text{MeV} \\
{}^{2}\mathrm{H} + {}^{2}\mathrm{H} &\;\rightarrow\; {}^{3}\mathrm{He} + n,               &\quad Q &= 3.27 \,\text{MeV} \\
{}^{2}\mathrm{H} + {}^{2}\mathrm{H} &\;\rightarrow\; {}^{3}\mathrm{H} + {}^{1}\mathrm{H}, &\quad Q &= 4.03 \,\text{MeV} \\
{}^{3}\mathrm{He} + {}^{4}\mathrm{He} &\;\rightarrow\; {}^{7}\mathrm{Be} + \gamma,        &\quad Q &= 1.59 \,\text{MeV}
\end{alignat}

\noindent These reactions constitute very simple examples of nuclear fusion, yet they hold great astrophysical significance, as they represent the fundamental processes that initiate stellar nucleosynthesis and release the energy that powers stars. Among all possible fusion reactions, the one with the largest cross section (and therefore the highest probability of occurring) at low energies is the deuterium–tritium (DT) fusion reaction:\begin{equation}
\hspace*{0pt}\hfill
{}^{2}\mathrm{H} + {}^{3}\mathrm{H} \;\rightarrow\; {}^{4}\mathrm{He} + n, 
\qquad Q = 17.6 \,\text{MeV}
\hspace*{0pt}\hfill
\end{equation}
In a more compact form, including the energy distribution of the products, it can be written as:
\begin{equation}
\hspace*{0pt}\hfill
\mathrm{D} + \mathrm{T} \;\rightarrow\; \alpha \,(3.5 \,\text{MeV}) + n \,(14.1 \,\text{MeV})
\hspace*{0pt}\hfill
\label{eq:DT}
\end{equation}

\noindent where the neutron carries about 80\% of the total reaction energy $Q$. \\ 

\begin{figure}[pos=!htbp]  
    \centering    \includegraphics[width=\columnwidth]{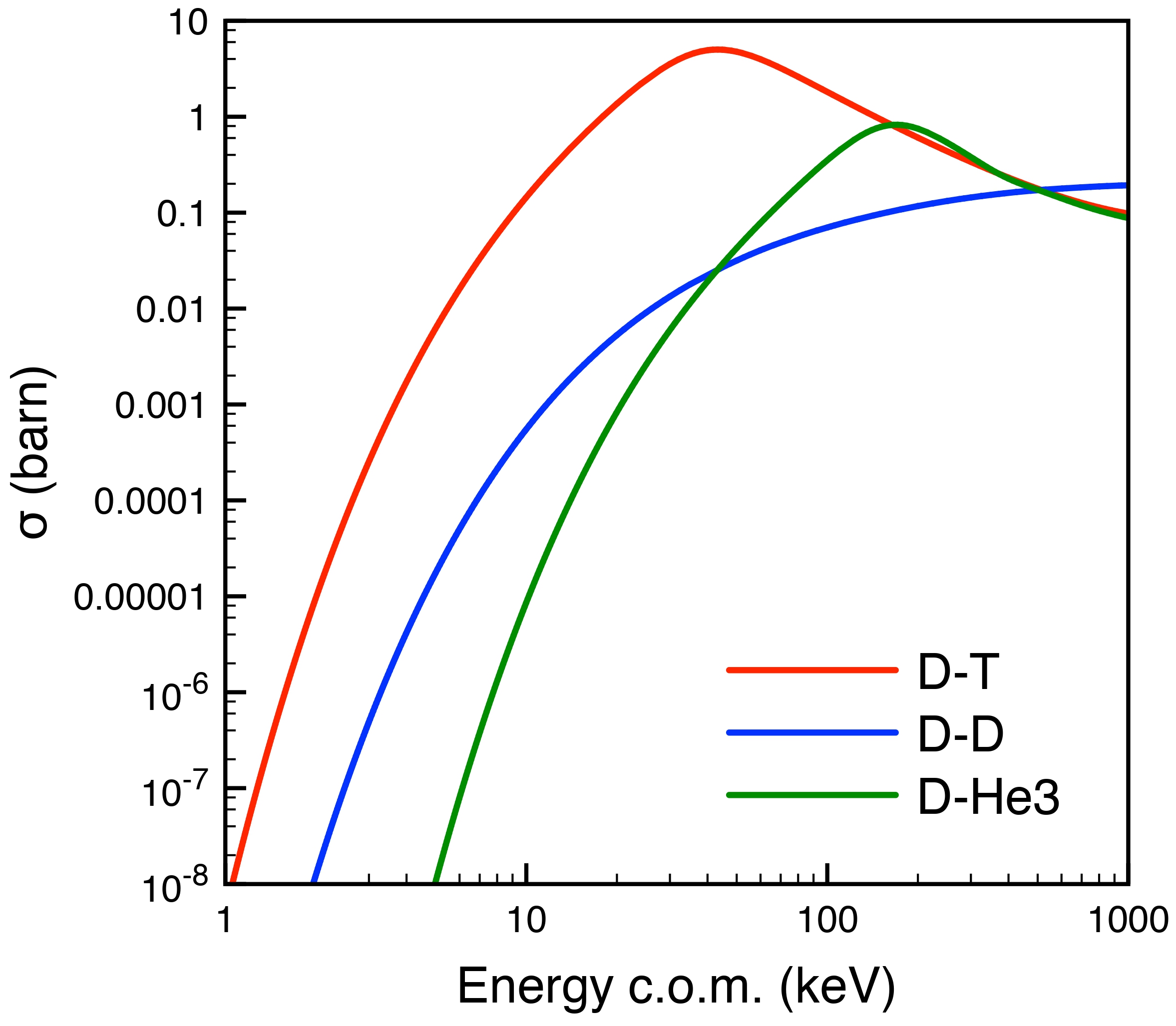}
    \caption{Fusion cross section for different nuclear reactions as a function of the centre-of-mass energy of the interacting nuclei. Extracted from \cite{perez2020spectroscopic}. Data from the International Atomic Energy Agency Nuclear Data Section — Evaluated Nuclear Data Files (ENDF).}
    \label{FigGabriel}
\end{figure}

Fig.\ref{FigGabriel} shows the comparison of fusion cross sections for several relevant reactions. As can be observed, for energies up to approximately 200~keV, the DT reaction is by far the most favourable. The typical conditions achieved in controlled fusion experiments fall within this energy range, which explains why the most common fuel in thermonuclear reactors is a deuterium–tritium mixture.

\noindent It is also worth noting that the Coulomb barrier of the DT reaction is about 0.34~MeV, significantly higher than the $\sim$10~keV usually attained in fusion plasmas \cite{krane1991introductory}. Consequently, as mentioned before, the reaction proceeds predominantly through quantum tunneling.\\

\subsection{Lawson Criterion}
\label{subsec:lawson}
The so-called Lawson criterion represents the minimum condition for the energy released by fusion to exceed the losses associated with plasma heating. When the energy released surpasses these losses, the net energy balance becomes positive, resulting in an overall energy gain. It was first formulated in 1955 by John David Lawson in a classified report \cite{lawson1807some} (later declassified and published in 1957 \cite{lawson1957some}) as a requirement that a thermonuclear reactor must satisfy to be energetically viable. Initially, Lawson expressed it in terms of the product of plasma density ($n$) and confinement time ($\tau$). The concept has evolved to the present day, where the so-called triple product (the product of plasma density ($n$), confinement time ($\tau$), and temperature ($T$)) is used as a metric, as shown later in Equation \ref{eq:triple_product}.\\

As mentioned before, the most convenient and most employed fuel is a mixture of deuterium and tritium. Therefore, according to the equipartition theorem of energy, the thermal energy per unit volume required to heat the plasma to a temperature $T$ is:\begin{equation}
\hspace*{0pt}\hfill
E_T = \frac{3}{2} k_B T \left(n_D + n_T + n_e \right)
\hfill\hspace*{0pt}
\label{eq:thermal_energy}
\end{equation}

\noindent where $k_B$ is Boltzmann's constant, and $n_D$, $n_T$, and $n_e$ are the densities of deuterium ions, tritium ions, and electrons; respectively \cite{phillies2012elementary}. On the other hand, the energy produced per unit volume in plasma fusion is given by:\begin{equation}
\hspace*{0pt}\hfill
E_F = n_D n_T \langle \sigma v \rangle Q \tau
\hfill\hspace*{0pt}
\label{eq:fusion_energy}
\end{equation}

\noindent where $\langle \sigma v \rangle$ is the fusion reaction rate, $Q$ is the energy released per fusion reaction, and $\tau$ is the confinement time \cite{zohuri2016plasma}.\\

Considering a 50\%--50\% deuterium-tritium fuel mixture, the density of each ion type in the plasma will be half of the total ion density ($n$): $n_D = n_T = n/2$. Moreover, at the temperatures involved, all atoms are fully ionised, and since these ions possess a single electron, $n_e = n$. Equations \ref{eq:thermal_energy} and \ref{eq:fusion_energy} can then be rewritten as:\begin{equation}
\hspace*{0pt}\hfill
E_T = 3 n k_B T
\hfill\hspace*{0pt}
\end{equation}
\vspace{-15 pt}
\begin{equation}
\hspace*{0pt}\hfill
E_F = \frac{1}{4} n^2 \langle \sigma v \rangle Q \tau
\hfill\hspace*{0pt}
\end{equation}

\noindent For a net energy gain, the condition $E_F > E_T$ must be satisfied. Ignoring possible losses and assuming ideal conditions, this requirement can be expressed, from the two previous expressions, as:\begin{equation}
\hspace*{0pt}\hfill
n \tau > \frac{12 k_B T}{\langle \sigma v \rangle Q}
\hspace*{0pt}\hfill
\label{eq:lawson1}
\end{equation}

\noindent Multiplying both sides by the temperature:\begin{equation}
\hspace*{0pt}\hfill
n \tau T > \frac{12 k_B T^2}{\langle \sigma v \rangle Q}
\hspace*{0pt}\hfill
\label{eq:triple_product}
\end{equation}

Due to the temperature dependence of the reaction rate (not explicitly shown), the right-hand side of Equation \ref{eq:triple_product} is more stable with respect to temperature than that of the previous inequality, making it easier to evaluate. This is the reason why the triple product is currently used as the standard metric. Equations \ref{eq:lawson1} and \ref{eq:triple_product} thus represent two ways to express the Lawson criterion for an equimolar deuterium–tritium plasma. Physically, the criterion can be summarised as follows: the higher the plasma density, the shorter the confinement time required to obtain fusion energy, and vice versa. Consequently, two main strategies emerge to exceed the criterion. One can either increase the plasma confinement time, without requiring a very high density; or increase the density so that the confinement time does not need to be as long. The first approach underlies magnetic confinement fusion, while the second corresponds to inertial confinement fusion.\\

These approaches, together with other intermediate or alternative schemes, will be discussed later. However, before proceeding, it is important to exercise caution when interpreting the Lawson criterion. This condition is necessary but not sufficient to guarantee a net energy gain in a thermonuclear reactor. It merely reflects the requirement that the fusion energy released by the plasma exceeds the energy delivered to it:\begin{equation}
\hspace*{0pt}\hfill
Q_{\text{plasma}} = \frac{\text{Energy released by the plasma}}{\text{Energy supplied to the plasma}} > 1
\hspace*{0pt}\hfill
\end{equation}

\noindent This does not imply that the total energy output of the reactor is greater than the total energy input. Additional energy is required to sustain confinement and the conversion efficiency of fusion energy into electricity is below 100\%, among other energy losses and inefficiencies. That is, the energy entering the reactor is greater than the energy reaching the plasma, and the energy leaving the reactor is less than that produced in the reactions. For this reason, it is convenient to introduce the ratio between the total output and total input energies of the reactor, which is defined as the \textit{fusion energy gain factor} (not to be confused with the reaction heat, which has units of energy):\begin{equation}
\hspace*{0pt}\hfill
Q = \frac{\text{Total output energy}}{\text{Total input energy}}
\hspace*{0pt}\hfill
\end{equation}

Surpassing the Lawson criterion \((Q_{\text{plasma}} > 1)\) does not imply therefore an actual net global energy gain. It is only from the so-called \textit{breakeven} point \((Q=1)\) that the fusion power generated equals the power required to heat and confine the plasma. Even beyond \textit{breakeven}, further energy input is necessary to achieve a self-sustained reaction (that is, the energy released by fusion heats the fuel more rapidly than it cools), thereby eliminating the need for external heating.
This condition, known as \textit{ignition} (ideally corresponding to \(Q\to\infty\), although in practice other parameters are used), is essential for the realisation of a practical thermonuclear reactor \cite{entler2023estimation}.\\  

\noindent Although the distinctions among the situations just described may appear subtle, the conclusions are fundamentally different in each case. Misinterpretation is common in the dissemination of controlled fusion, 
often leading society to overestimate the experimental results. 
As early as 1988, the Committee for Scientific and Technological Options Assessment of the European Parliament warned that \textit{the result of doing this could, in the very worst scenario, be the enormous waste of resources on a program that is simply not scientifically feasible} \cite{comentcomiteeuropeo}; however, many media outlets continue to magnify the reported achievements.\\

\subsection{Magnetic Confinement Fusion}
\label{subsec:magnetic}
For the achievement of controlled fusion, the temperatures that the plasma must reach are extreme, which precludes the use of material containers for direct containment. In their place, strong magnetic fields can be employed to confine and control the plasma without allowing it to come into contact with the walls of the vessel. This approach to achieving controlled nuclear fusion is known as \textit{magnetic confinement fusion} (MCF) and constitutes one of the main research lines in the field. \\

As a consequence of the Lorentz force, a charged particle in a uniform magnetic field moves helicoidally along the field lines. 
The motion can be decomposed into a longitudinal and a transverse component. Longitudinally, the particle is not confined, whereas transversely it is, with the radius of the orbit (the Larmor radius) being directly proportional to the particle's mass and inversely proportional to the magnetic field intensity. Due to the difference in masses, electrons rotate much faster and with significantly smaller Larmor radii than ions. In fusion reactors, magnetic fields are therefore designed with intensities such that the Larmor radius of the plasma ions is much smaller than the dimensions of the device. 
However, the challenge is not limited to this; it is also necessary that the geometry of the magnetic fields applied to the plasma ensures its stability for a sufficient time without particle loss.\\

\subsubsection{Open Confinement Systems: Magnetic Mirrors}
\begin{figure}[pos=!htbp]  
    \centering    \includegraphics[width=\columnwidth]{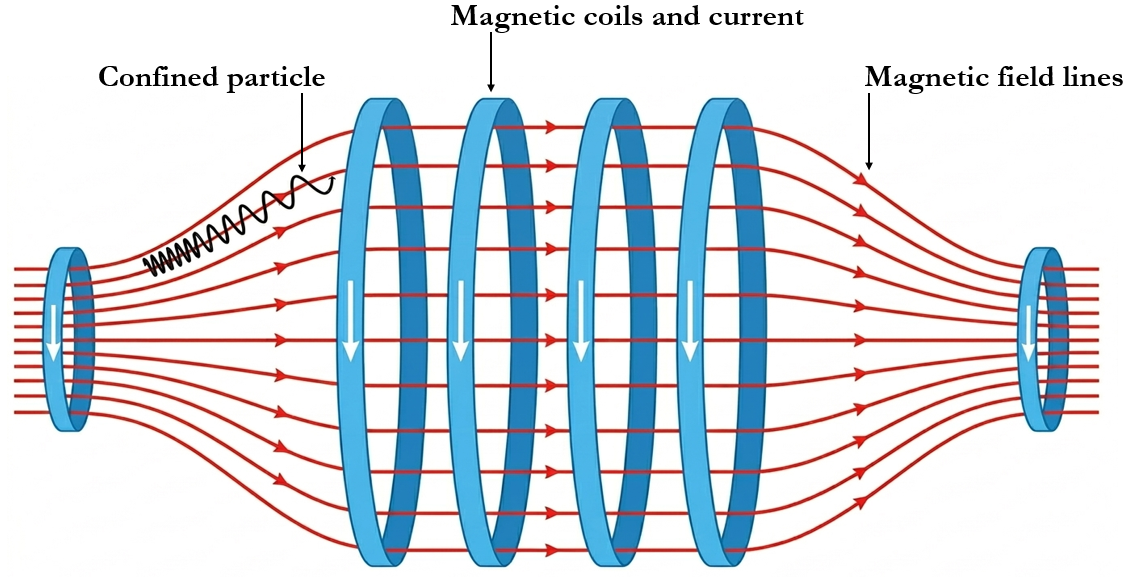}
    \caption{Schematic representation of a magnetic bottle configuration, illustrating how the magnetic field geometry induces reflection of moving charged particles, effectively reversing their direction of motion.}
    \label{Figmirror}
\end{figure}

When charged particles enter regions of higher magnetic field intensity, their perpendicular velocity increases while their longitudinal velocity decreases until it becomes zero, causing them to reflect. This configuration is referred to as a \textit{magnetic mirror}, and placing two of them in opposition forms what is called a \textit{magnetic bottle} \footnote{Although the term \textit{magnetic mirror} strictly refers to the reflection mechanism of charged particles in a magnetic field gradient, it is commonly used to denote magnetic confinement devices of this type.} \cite{post1959summary}, as illustrated in Fig.\ref{Figmirror}. In this way, particles approaching the ends experience an increasing force that eventually reverses their direction, returning them to the confinement region.\\

This geometry represents the simplest approach to magnetic plasma confinement and was one of the earliest concepts explored in fusion research during the 1950s. However, achieving effective plasma confinement with these devices is challenging: only particles with high perpendicular velocities can be reflected by the mirrors at the ends, whereas those with large longitudinal velocities escape the system. The result is particle loss and a non-Maxwellian velocity distribution of the confined population, which can give rise to instabilities. \\

Various devices of this type were developed by Russia (GOL-3, GDT, AMBAL-M), Japan (GAMMA-10), Korea (HANBIT), and the United States, which ultimately abandoned the concept in 1986 after shutting down the MFTF-B (\textit{Mirror Fusion Test Facility B}), just as it was ready for operation \cite{huang2018magnetic}. In recent years, some groups have revisited the concept with different objectives. For example, the construction in 2023 of KAIMIR (\textit{KAIST Mirror}) by KAIST (\textit{Korea Advanced Institute of Science and Technology}), serves as a platform to simulate plasma-wall interactions similar to those occurring in other configurations, although still far from achieving controlled fusion \cite{oh2024development}. The concept has regained interest through private initiatives too, as Realta Fusion, a University of Wisconsin–Madison spin-off founded in 2022, is developing compact mirror systems based on high-temperature superconducting magnets. Its WHAM experiment reached magnetic fields of 17 T in 2024 and a 2026 partnership with Commonwealth Fusion Systems highlights the growing industrial interest in the mirror approach \cite{killeen2026economics}.\\

\subsubsection{Toroidal Confinement Systems}
The solution to prevent the losses that occur in open confinement systems is to arrange the magnetic field lines so that they close entirely upon themselves within the containment chamber. This can be achieved through the appropriate arrangement of currents in coils forming a ring, which are referred to as closed toroidal confinement systems.\\

The simplest geometry of these systems is a torus formed by the coils that generate the magnetic field. However, this configuration is not suitable, since the fact that the coils are closer together in the inner region of the torus causes the magnetic field to be non-uniform. As a result, the trajectories of the particles deviate vertically and eventually strike the chamber wall. This drift can be compensated if the magnetic field lines, instead of being circular as in the previous case, are wound around the torus. To achieve this, a poloidal magnetic field can be superimposed on the toroidal field, so that the total magnetic field becomes helical and remains completely confined within the vessel. Since the early stages of research in magnetic confinement fusion, two main alternatives have emerged as possible geometric solutions to this problem: the tokamak and the stellarator configurations.\\  

\begin{figure*}[pos=!htbp]  
    \centering    \includegraphics[width=0.99\textwidth]{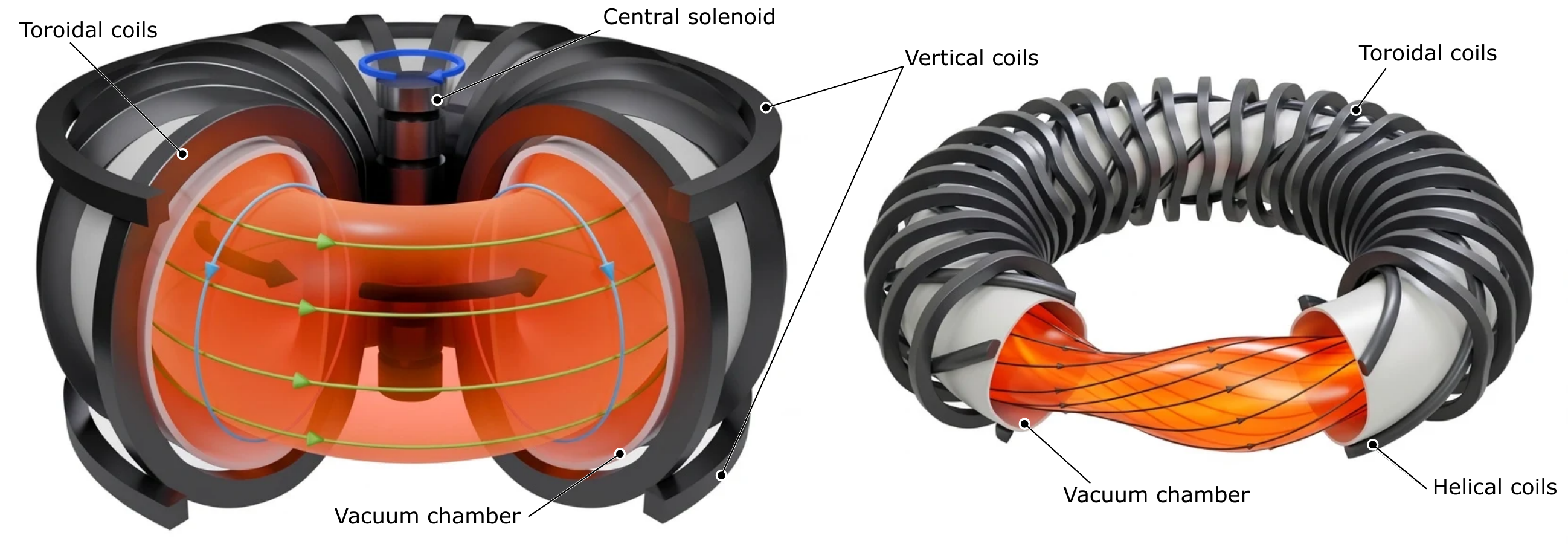} \vspace{-0.1cm}
    \caption{\textbf{Left:} Modern tokamak configuration: toroidal chamber with a D-shaped cross-section. The toroidal coils generate the toroidal magnetic field (green lines). The central solenoid carries a time-varying current (blue arrow), which induces a toroidal current in the plasma (thick black arrows). The latter, in turn, produces the poloidal magnetic field (cyan lines). The resulting total magnetic field is helicoidal and confines the plasma within the chamber. The vertical coils counteract plasma expansion. \textbf{Right:} Modern stellarator configuration: currents flowing through the coils directly produce the helicoidal magnetic field (black lines) which confines the plasma inside the chamber owing to the specific geometry of the device.}
    \label{Figtokstel}
\end{figure*}

In the current concept of the tokamak (an acronym derived from the Russian expression for \textit{toroidal chamber with magnetic coils}), the toroidal coils are wound around a vessel with a D-shaped cross section. At the centre of this arrangement lies a central solenoid, through which a varying current flows. This induces an electric field that drives the toroidal flow of ions and electrons in opposite directions. The resulting plasma current generates the poloidal field, giving rise to helically wound and confined magnetic field lines. An additional set of coils (vertical coils) is required to counteract the plasma expansion forces and to control its shape (see Fig.\ref{Figtokstel}) \cite{ongena2016magnetic}. Notably, the operation of a tokamak is necessarily pulsed, since the current flowing through the central solenoid must be alternately reversed and increased (as in a transformer) to sustain the plasma current. Such pulsed operation makes tokamaks inherently susceptible to instabilities.\\

The other main alternative in MCF, the stellarator configuration, overcomes this limitation and allows continuous reactor operation. In this case, the toroidal winding has a complex geometry designed to generate a helical magnetic field inside the chamber. That is, the poloidal component of the field is directly produced by the external coils, and there is no need to induce currents in the plasma, which avoids the risks associated with current disruptions. Although the operation of stellarators is simpler, the complex geometry of their winding (see Fig.\ref{Figtokstel}) makes the construction, design, and both theoretical and experimental descriptions of these reactors more challenging. As a consequence, their study was relegated to a secondary role compared to tokamaks, whose concept has been the most extensively investigated since the 1960s, when the real possibilities of magnetic confinement fusion began to be explored.\\

Examples of tokamak devices can be found in China (EAST), France (Tore Supra), South Korea (K-STAR), the United States (EFTR, ALCMOD, DIII-D), Russia (T-10), and the United Kingdom (JET) \cite{huang2018magnetic}, the latter being the largest functional tokamak in the world until 2023, when its operational stage concluded. The extensive investigation of the tokamak concept has culminated in the current construction of ITER and the future development of DEMO. However, this convergence has not yet occurred for stellarators, and thus meaningful comparisons between the two types of reactors still require further progress in the development of the latter. Nevertheless, several stellarators have operated over the past decades in the United States (CAT, HSX), Japan (LHD, CHS), Germany (W7-X, WEGA), Australia (H-1), and Spain (TJ1U, TJII, UST1) \cite{huang2018magnetic}. Their results demonstrate that the complex and delicate magnetic topology required for plasma confinement can, in fact, be successfully achieved by the stellarator concept \cite{pedersen2016confirmation}.

\subsubsection{Fundamental Aspects of Tokamak Reactors}
As tokamaks have historically played a central role in the development of MCF and remain the most extensively studied magnetic-confinement concept it is therefore useful to briefly review their main characteristics:

\begin{enumerate}[label=\roman*), leftmargin=1.25em]
\item \textbf{Plasma heating}  

Ohmic heating of the plasma, caused by the induced current, is not sufficient to reach the temperature required for fusion reactions to occur. Therefore, additional heating methods are necessary. Two main approaches exist: neutral beam injection and electromagnetic wave injection \cite{bonhomme2024nuclear}. The former consists of introducing high-velocity neutral particles into the plasma. Upon colliding with the plasma ions and electrons, they increase the plasma temperature. The injected particles are neutral deuterium atoms, which do not interact with the magnetic fields. After collisions, they become ionised, transferring their energy and integrating into the plasma. The second method is based on irradiating the plasma with high-frequency electromagnetic radiation. This radiation causes the charged particles to oscillate, transferring energy to the plasma. For optimal absorption, the frequency is chosen to resonate with the motion of the plasma particles. Thus, radiation injectors are designed to match the cyclotron frequencies of the plasma electrons and/or ions, corresponding to approximately $170 \, \text{GHz}$ and $40$--$55 \, \text{MHz}$, respectively, for the ITER tokamak device. \\ 

\item \textbf{In-vessel components}  

As deuterium and tritium are consumed in fusion reactions, alpha particles and high-energy neutrons are produced (\ref{eq:DT}). Three major challenges then arise: progressive depletion of the fuel, extraction of neutron energy, and removal of impurities and alpha particles from the plasma. To address the first two, the concept of \textit{breeding blanket} was introduced. It consists of the inner lining of the chamber, designed to synthesise tritium, shield the reactor exterior from radiation, and absorb fast neutrons, converting their energy into electricity \cite{federici2023testing}.  \\

Deuterium and tritium must be continuously injected to sustain fusion reactions. Deuterium is readily available and can be injected directly into the reactor using the aforementioned neutral beam injectors. Tritium, however, is a \textit{$\beta$}-emitting radioisotope with a half-life of $12.3$ years. For this reason, tritium production inside the reactor is pursued by means of lithium-containing breeding blankets through the following nuclear reactions \cite{cowley2016quest}, where the incident neutrons originate from DT fusion:\begin{align}
{}^{6}\mathrm{Li}+n &\!\rightarrow\! \alpha+\mathrm{T}, && Q=4.78\,\text{MeV}
\label{eq:Lithium1}\\
{}^{7}\mathrm{Li}+n &\!\rightarrow\! \alpha+\mathrm{T}+n, && Q=-2.47\,\text{MeV}
\label{eq:lithium2}
\end{align}

Therefore, the fusion reaction is initiated with a small initial amount of deuterium and tritium. Afterwards, deuterium is continuously injected into the plasma, while tritium is generated \textit{in situ} within the lithium-containing blankets by neutrons produced in DT fusion. The high-energy neutrons produced in DT fusion can alternatively thermalise through elastic and inelastic collisions with nuclei of the blanket materials. This process deposits energy into the blanket as heat, which can then be extracted using a coolant system, such as water or a liquid metal, to produce steam that drives turbines for electricity generation. Several types of breeding blankets are currently under investigation, ranging from liquid lithium-lead alloys to solid ceramic blankets. Moreover, materials such as beryllium are studied to enhance neutron multiplication, forming a layer (the so-called \textit{first wall}) that coats the blanket interior \cite{alba2022materials}. The enhanced neutron flux resulting from this multiplication increases tritium production within the blanket. \\  

To address the final challenge (impurity removal), a final key component is incorporated into the chamber lining. Once the alpha particles from DT reactions thermalise (\textit{helium ash}), they must be removed as their accumulation dilutes the plasma, reducing its reactivity. To achieve this, a \textit{divertor} is located at the bottom of the chamber lining. Its function is to collect and extract helium ash and other impurities, which are guided to this region through the magnetic field configuration. It also collects energy and particles from the plasma edge, directing them to specially designed plates to protect the reactor \cite{song2014tokamak}.\\ 
\end{enumerate}

\subsubsection{Evolution of Magnetic Confinement Fusion}
Various types of devices were designed and tested during the early years of magnetic fusion research. A turning point occurred in 1968, when the T-3 tokamak at the Kurchatov Institute (Moscow, USSR at the time) achieved the highest temperature and confinement time ever obtained by any device up to that point \cite{rutherford1980tokamak}. This success redirected the global MCF programme towards tokamaks and motivated interest in the construction of large reactors, leading to the proposal of JET in 1975, among others. In the last quarter of the $\mathrm{20}^{\mathrm{th}}$ century, numerous tokamak experiments were carried out, yielding promising results. In 1991, energy on the order of megawatts was produced for 2 seconds using tritium as fuel for the first time \cite{jet1992fusion}. In 1994, the U.S. \textit{Tokamak Fusion Test Reactor} (TFTR) generated more than 10 MW of power, corresponding to a gain factor $Q$ of 0.27 \cite{mcguire1995review}. The greatest achievement came in 1997, when JET produced 16 MW of power, corresponding to $Q = 0.65$ \cite{keilhacker1999high}.\\

Although these advances were highly significant, no magnetic-confinement device has since surpassed the latter power record achieved by JET, revealing that MCF reactors are still far from reaching \textit{breakeven}, and even further from \textit{ignition}. Nevertheless, substantial progress has been made in other key aspects of fusion performance. In its final DT experimental campaigns, JET produced 69 MJ of fusion energy over a 5 second pulse in 2023 \cite{vianello2026results}, setting a new benchmark for sustained fusion performance compared with its previous power record. Meanwhile, superconducting tokamaks such as EAST, KSTAR, and JT-60SA have increasingly focused on long-pulse operation and reactor-relevant plasma conditions. In particular, EAST sustained a plasma at temperatures of $~10^8$ K for over 17 minutes in 2025 \cite{yan2025east}, representing a major milestone in long-duration plasma operation. Stellarators have also achieved important advances, with Wendelstein 7-X demonstrating confinement performance comparable to that of tokamaks while retaining the potential for disruption-free operation as it achieved a record long-pulse triple product sustained for 43 seconds, as well as an energy turnover of 1.8 GJ over 6 minutes during its 2025 experimental campaign \cite{krier2026realtime}.\\

The MCF landscape is also becoming increasingly diversified. Although ITER remains the largest and most ambitious MCF project to date, its role is primarily to establish the scientific and technological foundations for future fusion reactors rather than to produce net electricity. Launched in 2007, ITER is intended to demonstrate the feasibility of burning plasmas at reactor-relevant conditions and to address key issues for future tokamak reactors, including plasma stability, breeding-blanket technologies, and the handling of fusion-neutron energy. The next step, DEMO, is envisaged as a demonstration reactor aimed at assessing the practical and commercial feasibility of MCF. At the same time, several major experimental and prototype devices are now under construction or planned, including the Chinese BEST programme and the high-field SPARC tokamak, while research also continues on smaller MCF concepts such as magnetic mirrors. For a comprehensive and detailed overview of the current worldwide MCF programme, including these facilities, reference \cite{li2026overview} provides an excellent resource.\\

The main challenges in achieving MCF are related to plasma instability control, the development of suitable materials for the chamber lining, and the design of superconducting magnets. Addressing these issues requires expertise across diverse fields, ranging from plasma physics and materials science to artificial intelligence and cryogenics. Section \ref{sec4} examines these technical aspects and the ongoing research efforts aimed at overcoming them. Furthermore, as discussed in Section \ref{sec1}, it is worth recalling that the success of fusion projects depends not only on scientific advances, but also on international funding and cooperation.\\

\subsection{Inertial Confinement Fusion}
\label{subsec:inertial}
In contrast to magnetic confinement fusion, another approach emerges that does not rely on a prolonged confinement of the plasma but rather on a very rapid compression of the fuel. According to the Lawson criterion, higher plasma densities and pressures allow for shorter confinement times than those required in magnetic fusion. This technique is referred to as \textit{inertial confinement fusion} (ICF) and represents the other primary research avenue in fusion. The basic concept is to compress small pellets containing deuterium and tritium to reach extreme densities, thereby inducing fusion reactions. During a sufficiently short time, the inertia of the compressed material prevents the particles from dispersing, ensuring that fusion reactions occur; hence the term \textit{inertial} \cite{mccracken2006fusion}. This compression can be applied either directly to the fuel or indirectly through additional elements, which are the two conventional and main approaches of ICF.\\  

The targets consist of spherical pellets a few millimetres in diameter with multiple concentric layers. At the innermost region lies a sphere containing low-density DT gas, surrounded by a thin layer of liquid or solid DT, which constitutes the main fuel mass (approximately 95\% of the DT mass in the target). The presence of this cold layer is the reason these targets are commonly referred to as \textit{cryogenic targets} \cite{perez2020spectroscopic}. A final layer, called the \textit{ablator}, covers the fuel and can be composed of various materials such as plastic, high-density carbon, beryllium, or boron carbide. The latter three materials offer superior properties in terms of achieving higher pressures, but their crystalline structures complicate manufacturing and promote the development of hydrodynamic instabilities during compression \cite{betti2016inertial}.\\

\subsubsection{Direct Inertial Confinement}
\begin{figure*}[pos=!htbp]  
    \centering    \includegraphics[width=0.83\textwidth]{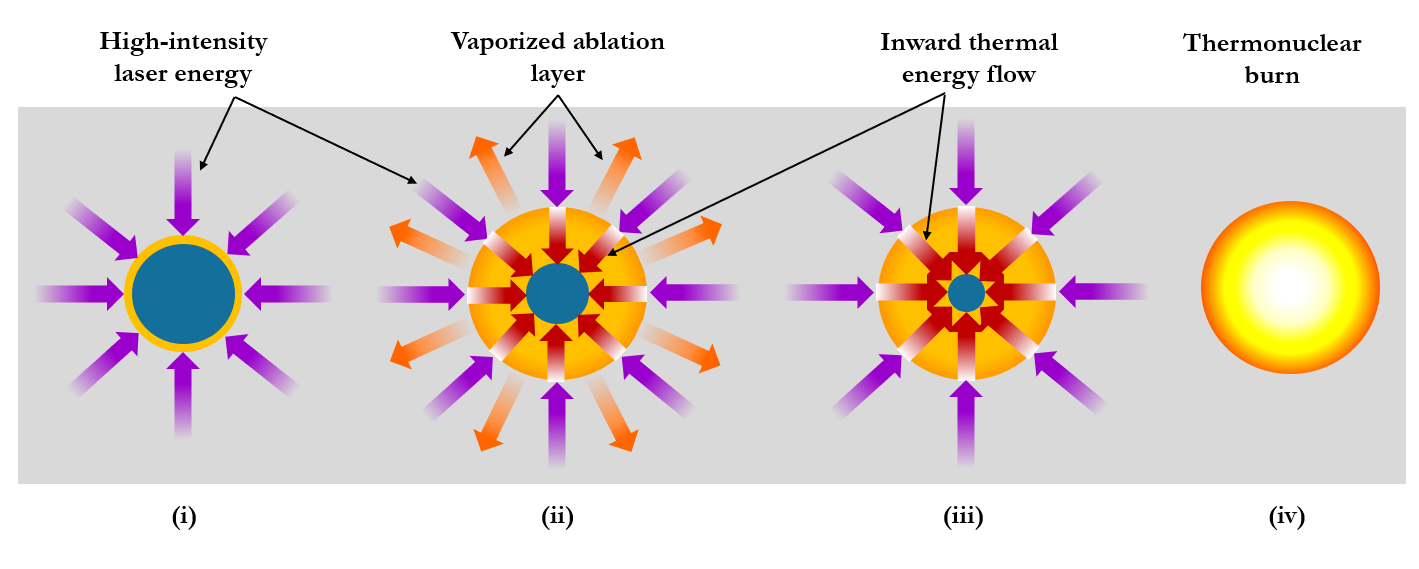} \vspace{-0.5cm}
    \caption{Schematic illustration of the inertial confinement fusion implosion process. The laser energy is deposited onto the ablator, initiating compression (i). As the ablator plasma expands, the resulting reaction forces compress the fuel (ii). Compression halts (stagnation), and fusion reactions begin in the central region or \textit{hot spot} (iii). The burn wave then propagates, leading to additional fusion reactions (iv).}
    \label{Figimplosion}
\end{figure*}

In direct inertial confinement, multiple high-energy lasers are focused symmetrically directly onto the target, which is placed in vacuum. The laser energy deposited on the ablator creates a plasma that surrounds the fuel spherically and expands outward, generating a reaction force toward the interior of the capsule; an implosion. At a certain point, the implosion reaches maximum compression and ceases (\textit{stagnation}). In the centre of the target, compression is maximal and the temperature is extreme, such that fusion reactions begin to occur. This region of severe conditions is referred to as the \textit{hot spot}, from which a burn wave propagates through the fuel, producing additional fusion reactions (see Fig.\ref{Figimplosion}).\\  

The process must therefore be as uniform as possible, requiring a symmetric target and an isotropic distribution of the deposited laser energy. Otherwise, the implosion will be asymmetric, and the necessary compression will not be achieved due to so-called Rayleigh-Taylor instabilities (hydrodynamic instabilities caused by density differences in the plasma) \cite{brueckner1992inertial}. In practice, it is impossible to completely avoid these instabilities for two reasons: the inability to manufacture a perfectly spherical target and the impossibility of achieving compression with an infinite number of perfectly focused laser beams. Consequently, the indirect approach to ICF was developed, which partially mitigates the second issue by avoiding direct laser irradiation on the target.\\

\subsubsection{Indirect Inertial Confinement}
\begin{figure}[pos=!htbp]  
    \centering    \includegraphics[width=\columnwidth]{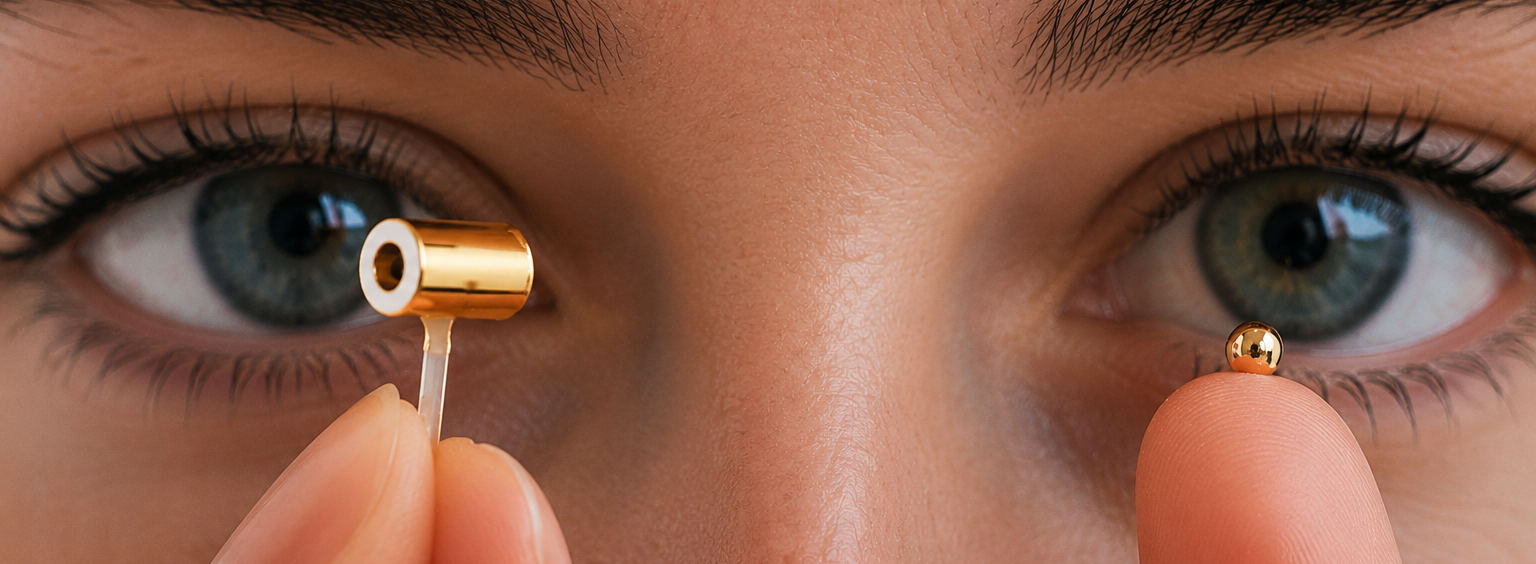} \vspace{-0.3cm}
    \caption{Illustration of a gold hohlraum and a cryogenic fuel capsule used in ICF to provide a sense of their dimensions. \textit{Hohlraums} have a typical length of about 1 cm and a diameter of 5.75 mm.}
    \label{Figeyes}
\end{figure}

\begin{figure*}[pos=!htbp]  
    \centering    \includegraphics[width=0.85\textwidth]{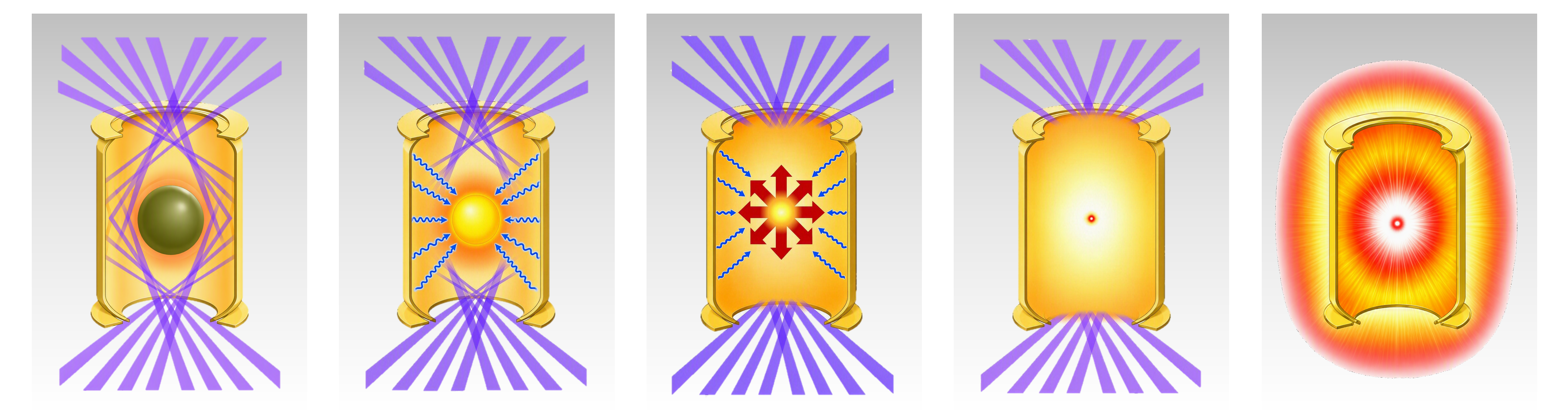}
    \caption{Schematic representation of the stages of the implosion process in indirect ICF. From left to right: laser irradiation of the inner walls of the \textit{hohlraum} (purple), conversion of laser energy into X-ray radiation (blue), ablation-driven implosion of the fuel capsule (the red arrows indicate the outward-directed flow of ablated material, which drives the inward acceleration of the remaining capsule), ignition of the compressed fuel, and subsequent release of fusion energy.}
    \label{FigindirectICF}
\end{figure*}

In indirect ICF, the cryogenic target is placed inside a cavity called \textit{hohlraum} (German term for \textit{empty space}) made of gold. Fig.\ref{Figeyes} shows an illustration of typical \textit{hohlraums} and cryogenic targets, providing insight into their remarkably small dimensions. The lasers do not irradiate the pellet directly, but rather impinge on the inner walls of the \textit{hohlraum}, generating a gold plasma that surrounds the DT capsule and emits radiation predominantly in the form of X-rays \cite{atzeni2021inertial}. As in the direct approach, this radiation vaporises the ablator, initiating the compression process, stagnation, and subsequent fusion reactions (Fig.\ref{FigindirectICF}). The material of the \textit{hohlraum} must have a high atomic number and high density to ensure high opacity to X-ray radiation and minimise radiative energy loss to the cavity walls. Gold fulfills both requirements and is also abundant, which facilitates manufacturing these components. Another suitable material is depleted uranium. Although its use has not been as widespread as gold, its performance is currently under increasing investigation \cite{guo2015uranium}.\\

Furthermore, the \textit{hohlraum}'s dimensions and geometry, together with the focusing of the lasers, are chosen to maximise the symmetry of the implosion. Of particular importance is the ratio between the inner diameter of the cavity and the outer radius of the capsule. A typical \textit{hohlraum} consists of two laser entrance holes located at the longitudinal ends of the cavity, and the target is held at its centre by a thin membrane (with a typical thickness ranging from 15 to 110 nm) \cite{hammel2016simulations}. Additionally, \textit{hohlraums} are usually filled with a gas (typically helium) to slow the expansion of the gold plasma. Without it, the plasma would expand rapidly and absorb part of the laser energy, causing issues such as modifying the X-ray distribution and reducing the efficiency of laser-to-X-ray energy conversion. The gas is contained within the cavity by plastic windows positioned at the laser entrance holes \cite{hall2017relationship}.\\

Various laser-plasma interaction processes occur within the \textit{hohlraum}, affecting the symmetry of the implosion. These interactions and environments are highly complex, but techniques such as X-ray spectroscopy can provide information about the implosion process \cite{hudson2006x}. Although the energy reaching the target is lower than in the direct ICF approach, the radiation generated by the \textit{hohlraum} produces a more spherically symmetric compression \cite{atzeni2021inertial}. Moreover, since Rayleigh-Taylor instabilities decrease as radiation frequency increases \cite{lindl1995development}, indirect X-ray-driven compression results in higher-quality implosions than the direct approach.\\

\subsubsection{Evolution of Inertial Confinement Fusion}
After the first experimental demonstration of the laser in 1960, John Nuckolls, Edward Teller, and other researchers at \textit{Lawrence Livermore National Laboratory} (LLNL) began investigating whether small fuel pellets could be imploded to thermonuclear conditions using intense lasers \cite{johnsoninertial}. It was not until 1972 that inertial confinement fusion was formally proposed by John Nuckolls \cite{nuckolls1972laser}, although at that time several laser-driven implosion programmes were already underway in the United States. In 1974, the private company \textit{KMS Fusion Inc.} announced the production of thermonuclear neutrons through the laser irradiation of DT targets. This announcement attracted significant attention due to the controversy surrounding private involvement in such projects, but it also stimulated research in ICF \cite{johnsoninertial}. This period marked the beginning of the construction of high-energy laser facilities: LLNL operated the Janus laser in 1974, the Shiva laser in 1978, and the Nova laser in 1984, among others. However, experimental results indicated that achieving fusion in these facilities was not feasible \cite{lindl1993icf}, motivating the initiation of the \textit{National Ignition Facility} project, whose construction started in 1997 and concluded in 2009. Today, the NIF is the largest laser ICF facility in the world, comprising 192 neodymium laser beams and having achieved significant progress in recent years.\\

Using the indirect drive approach, NIF reached plasma gains of 0.72 in 2021, marking a major step toward net energy gain. This milestone was surpassed in December 2022, when NIF achieved a target gain of 1.5, producing for the first time more fusion energy than the laser energy deposited on the target \cite{abu2024achievement}. This result marked the first laboratory demonstration of ignition and exceeded the record set at JET in 1997 ($Q = 0.65$), which remained the benchmark for MCF for more than two decades. Ignition was subsequently demonstrated repeatedly \cite{di2024nif}, with the most significant advance to date coming in April 2025, when a record $Q = 4.13$ was obtained \cite{clark2026improved}. By December 2026, NIF had achieved ignition on 12 separate occasions, with the latest  experiment on $\mathrm{18}^{\mathrm{th}}$ October 2026 producing 2.2 MJ of fusion energy and a target gain above unity, demonstrating that reproducibility of ignition is indeed possible \cite{LLNLAchievingFusionIgnition}.\\  

Concurrently, other ICF facilities have emerged, such as \textit{Laser MegaJoule} (LMJ) in France and \textit{Shenguang III} (SGIII) in China, although their progress has not yet matched that of the NIF. In Europe, the HiPER+ consortium is pursuing an additional direct-drive facility. However, ICF research faces funding challenges, partly due to the dual-use nature of the technology for nuclear weapons simulation and energy production. Most laser projects and facilities are supported by national defence programmes in the United States, France, Russia, China, and the United Kingdom.\\

Academic research in ICF remains limited and insufficiently coordinated, with only two multi-beam intermediate-energy lasers —OMEGA in the United States and Gekko-XII in Japan, delivering 30 kJ and 3.5 kJ, respectively— hindering the advancement of this technology \cite{tikhonchuk2020progress}. Beyond these limitations, further progress in ICF requires achieving high-quality implosions by minimising asymmetries arising from non-uniform laser illumination, target imperfections, and the presence of structures such as the membrane supporting the capsule. These challenges along with recent developments in ICF are discussed in detail in Section \ref{sec4}.\\

\subsection{Alternative Approaches}
\label{subsec:alternatives}
In addition to the conventional magnetic and inertial confinement methods already discussed, 
there exist other alternative approaches to achieve controlled nuclear fusion, some of which include: 

\begin{itemize}
    \item \textbf{Fast ignition and shock ignition:} These are alternative approaches within inertial confinement fusion in which the compression and \textit{hot spot} formation stages are separated. The fuel is imploded at a lower velocity than in conventional ICF, and close to stagnation a pulse of electrons or ions (\textit{fast ignition}) \cite{badziak2007progress} or an intense laser-generated shock wave (\textit{shock ignition}) \cite{atzeni2014shock} is applied to form the \textit{hot spot}.
    
    \item \textbf{Magneto-inertial fusion:} This method combines ICF compression with reduced thermal transport and enhanced $\alpha$-particle heating through the use of magnetic fields, thereby relaxing the implosion requirements \cite{wurden2016magneto}.
    
    \item \textbf{Pinch confinement (Z-pinch):} A rapidly increasing current is passed through a DT plasma, generating a magnetic field that compresses it to thermonuclear conditions \cite{chittenden2000z}.
\end{itemize}

\noindent Although these alternative methods for achieving controlled nuclear fusion are not as prominent as MCF or ICF, their exploration complements them and enriches the interdisciplinary nature of fusion research groups.\\

\section{Hybrid Fusion-Fission Reactors}
\label{sec3}
Throughout the first section, it has been noted that, despite the technological advances achieved in fission reactors, public concerns regarding their safety and the management of their radioactive waste still persist. At the same time, both that section and the following one have hinted that, despite the remarkable progress made in nuclear fusion research, this technology is not expected to reach the stage of commercial energy production for at least the next three decades. In light of this situation, renewed interest has emerged in a third nuclear alternative that integrates features of both technologies in the form of a \textit{hybrid reactor}, which constitutes the central focus of this third section.\\

\subsection{Concept of Hybrid Reactor}
\label{subsec:hybridconcept}
Hybrid fusion–fission reactors (or simply hybrid reactors) refer to nuclear systems that use the neutrons produced in nuclear fusion to induce fission reactions in an adjacent subcritical multiplying medium. The fusion components are commonly referred to as the \textit{driver}, while the fission components are known as the \textit{blanket}, as they consist of an inner layer similar to the previously described breeding blankets \cite{greenspan1984fusion}. The first studies of such systems began in the 1950s in the United States, with their primary purpose being the production of plutonium for military applications, which is why these projects remained classified until 1958 \cite{tenney1976brief}. From that point onward, numerous hybrid reactor designs were investigated; however, by the 1980s, their inability to compete with the feasibility of conventional fission reactors led to their decline. Recently, interest in these systems has re-emerged, now conceived as a temporary and intermediate stage intended to support the transition toward achieving nuclear fusion as a commercially viable energy source.\\

The motivations for the development of hybrid reactors are diverse, ranging from energetic advantages to the management of radioactive waste. The most relevant ones can be summarised as follows:

\begin{enumerate}[label=\roman*., leftmargin=1.25em]
    \item \textbf{Less stringent energy condition}: In a hybrid reactor, the surrounding blanket acts as a multiplying medium: when a neutron generated by fusion induces a fission event, its 14.1 MeV (\ref{eq:DT}) are converted into a significantly larger amount of energy ($\sim$200 MeV for the fission of $^{238}$U, for instance). The energy multiplication occurring within the fission blanket therefore facilitates surpassing the Lawson criterion more easily, substantially relaxing the energy requirements of a pure fusion system \cite{de2010tercera}. A pure fusion reactor requires a plasma gain factor $Q_{\text{plasma}} \gg 10$ to become economically viable; however, a hybrid reactor could be feasible with $Q_{\text{plasma}} \approx 5{-}10$, owing to the additional energy contribution from fission. This enables reactor operation with lower energy conversion efficiency, shorter confinement times, and reduced overall system constraints \cite{moir2014fusion}.\\
    \vspace{-0.2cm}
    \item \textbf{Research in nuclear fusion}: The less demanding physical requirements offered by the hybrid option have led members of the fusion research community to consider it as a genuine intermediate approach toward the realisation of pure fusion reactors. The development of hybrid systems can thus serve as a testing facility for materials, plasma confinement, plasma--wall interactions, and magnetohydrodynamic instabilities, without the highly restrictive energy conditions associated with conventional fusion reactors \cite{freidberg2009fusion}.\\
    \vspace{-0.2cm}
    \item \textbf{Production of fissile fuel}: A \textit{fissile} material is defined as one capable of undergoing a fission reaction with low-energy (thermal) neutrons. Conversely, a \textit{fertile} material is one that can be converted into a fissile isotope through neutron capture. $^{235}\mathrm{U}$ and $^{239}\mathrm{Pu}$ are paradigmatic examples of fissile isotopes and, together with $^{233}\mathrm{U}$, serve as the primary fuels in current fission reactors. Among fertile isotopes, $^{238}\mathrm{U}$ and $^{232}\mathrm{Th}$ stand out due to their natural abundance. Hybrid reactors can therefore be designed to incorporate these fertile materials into their blankets, allowing their transmutation into fissile isotopes through the following nuclear reactions \cite{moir2014fusion}:{\small\begin{align}
n + {}^{238}\mathrm{U} &\;\rightarrow\; {}^{239}\mathrm{U} \xrightarrow[\;24~\text{min}\;]{\beta^-} {}^{239}\mathrm{Np} \xrightarrow[\;2.4~\text{d}\;]{\beta^-} {}^{239}\mathrm{Pu} \label{eq:U238transmutation} \\
n + {}^{232}\mathrm{Th} &\;\rightarrow\; {}^{233}\mathrm{Th} \xrightarrow[\;22~\text{min}\;]{\beta^-} {}^{233}\mathrm{Pa} \xrightarrow[\;27~\text{d}\;]{\beta^-} {}^{233}\mathrm{U} \label{eq:Th232transmutation}
\end{align}}

In this process, the 14.1~MeV fusion neutrons (\ref{eq:DT}) must be slowed down, since $^{238}\mathrm{U}$ and $^{232}\mathrm{Th}$ have a higher probability of undergoing fission at higher neutron energies \cite{de2010tercera}. It is therefore desirable to include moderator and neutron-multiplier materials in the blanket to enhance its breeding capability.
As \textit{Light Water Reactors} (the most widespread conventional fission reactors) use the fissile products generated through the above reactions as fuel, hybrid reactors can then serve to produce this fuel from the much more abundant isotopes $^{238}\mathrm{U}$ and $^{232}\mathrm{Th}$.\\
    \vspace{-0.2cm}
    \item \textbf{Transmutation of long-lived fission products and actinides}: Long-lived and highly radiotoxic wastes produced by conventional nuclear power plants constitute a major challenge in terms of both management and public acceptance. Hybrid reactors thus present themselves as a viable solution by acting as systems for the transmutation of radioactive wastes arising from the nuclear fuel cycle into shorter-lived, non-fissile residues. Transmutation of actinides and transuranics requires a high-energy neutron source to induce fission in them. The neutrons produced in fusion reactions are well suited for this purpose, while the substantial energy released by the induced fissions is concurrently recovered \cite{gohar2001fusion, feng1995transmutation}. Although complete transmutation cannot be achieved, the capacity to reduce radiotoxicity represents the principal value of hybrid reactors. Final repositories for residual wastes remain necessary, but the resulting wastes are of a less hazardous nature and are easier to store and manage \cite{freidberg2009fusion}.\\
    \vspace{-0.2cm}
    \item \textbf{Suppression of criticality hazards}: The fission blanket operates in a subcritical multiplication regime since neutrons are supplied externally by the \textit{driver}; therefore, there is no requirement to concentrate fissile material to attain a critical mass. Consequently, a criticality excursion of the reactor is physically precluded \cite{piera2010hybrid}.\\
    \vspace{-0.2cm}
    \item \textbf{No fuel enrichment requirement}: The only naturally occurring fissile isotope is $^{235}\mathrm{U}$, which constitutes ~$0.72\%$ of natural uranium. Contemporary fission reactors require uranium fuel containing roughly $4\%$ $^{235}\mathrm{U}$, which necessitates enrichment of natural uranium. In hybrid reactors, because the fissionable blanket remains subcritical and may use natural uranium or thorium (\ref{eq:U238transmutation}, \ref{eq:Th232transmutation}), the necessity for fuel enrichment is avoided. While this feature partially reduces the association of these reactors with weapons proliferation, their capability to generate fissile isotopes (particularly $^{239}\mathrm{Pu}$) demands strict oversight. As an additional safety measure, part of the produced $^{239}\mathrm{Pu}$ can be converted into $^{240}\mathrm{Pu}$ by neutron capture to increase the $^{240}\mathrm{Pu}$ fraction above~7\%, thereby rendering the material unsuitable for use in nuclear explosives \cite{moir2014fusion}.\\   
\end{enumerate}

\subsection{Characteristics of Hybrid Systems}
\label{subsec:hybriddesign}
The design characteristics of hybrid reactors are virtually identical to those of fusion reactors presented in Section \ref{sec2}. The fusion plasma is confined within a vacuum containment chamber, whose lining incorporates protective components that isolate the reactor interior from the external structural components while its blanket breeds tritium and converts neutron energy into heat. In hybrid reactors, the blanket differs, as it must also generate fission energy, breed fissile material, and/or transmute radiotoxic elements. Since this represents the only significantly distinct feature compared to pure fusion reactors, it constitutes the primary focus of discussion and analysis regarding hybrid system designs.\\

\subsubsection{Hybrid Reactor Operation Modes}
\begin{figure}[pos=!htbp]  
    \centering    \includegraphics[width=0.95\columnwidth]{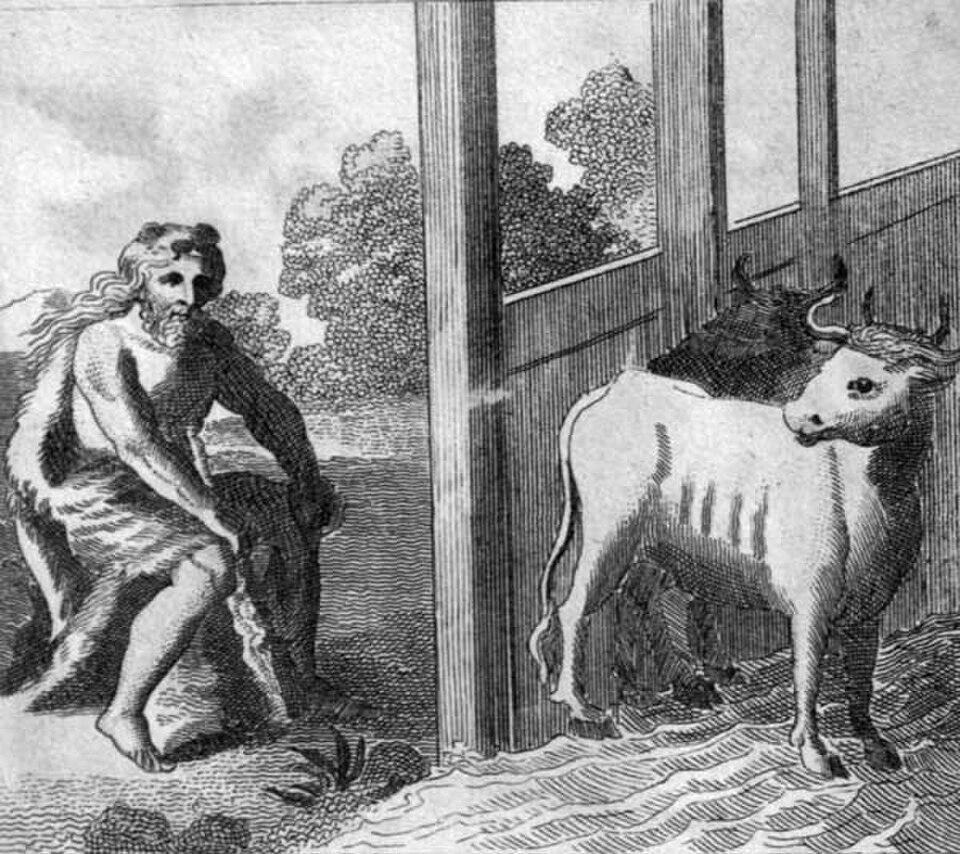}
    \caption{Hercules cleansing the stables of King Augeas in the 1808 illustration \textit{The Twelve Labours of Hercules, Son of Jupiter \& Alcmena}. The episode inspired the terminology used for \textit{augean} fusion--fission reactors and their waste-transmutation purpose.}
    \label{fig:hercules_augean}
\end{figure}

Following L. Lidsky's proposal \cite{lidsky1975fission}, fusion–fission reactors can be classified according to their predominant functionality into \textit{symbiotic}, \textit{hybrid}, and \textit{augean} reactors. Symbiotic reactors primarily produce fissile fuel, whereas hybrid reactors mainly generate energy. Augean systems (named after the mythological King Augeas whose stables required a herculean cleaning, see Fig.\ref{fig:hercules_augean}), essentially transmute radioactive waste from fission reactors into less hazardous products. The main design difference between the operational modes is found in the blanket, which incorporates a higher fraction of specific materials depending on the intended purpose in each case. Moreover, fusion–fission reactors typically operate within an intermediate spectrum between these modes. For instance, in a symbiotic system, the blanket is designed to be highly fertile, yet significant energy is still obtained from the possible fission of the blanket materials.\\

\subsubsection{Hybrid Blanket Designs}
The design of blankets in hybrid reactors must be highly efficient, as their performance is sensitive to the amount of structural material located within the fertile region. Unintended neutron absorptions degrade performance by reducing both the neutron multiplication rate and fuel production \cite{schultz1981gas}. Structural materials must therefore be carefully selected to minimise parasitic neutron absorption while providing the mechanical and thermal properties required for reactor operation \cite{moir1981fusion}. In addition, their activation must be considered from a radiological perspective, as it can increase radiation dose rates and pose additional challenges for reactor maintenance (as in conventional fusion blankets).\\

Depending on the reactor's primary purpose, the blanket will be composed of different materials. A wide range of possibilities have been discussed throughout the years, which can be summarised as follows \cite{schultz1981gas, moir2014fusion}: In hybrid systems designed for energy production, blankets are enriched with fissionable materials to maximise energy output (\textit{fast fission blankets}). In symbiotic systems, blankets aim to minimise energy production (\textit{fission-suppressed blankets}) in favour of enhancing neutron multiplication for fuel breeding via neutron capture. Fission suppression in this case is a safety measure, reducing residual heat levels in an accident or maintenance shutdown, achieved through the inclusion of neutron moderators such as beryllium. Finally, in augean systems, fission waste intended for transmutation is incorporated, as fusion neutrons induce a higher destruction of actinides by fission than conversion into heavier transuranics via neutron absorption. In all cases, the blanket must include lithium to enable tritium breeding (see Eqs. (\ref{eq:Lithium1}) and (\ref{eq:lithium2})).\\

\subsection{Evolution of Hybrid Reactors}
\label{subsec:hybridevolution}
In addition to a variety of minor models, several conceptual designs of hybrid reactors have been developed since their initial proposal in the 1950s. The LLNL initially designed hybrid reactors using magnetic mirrors as \textit{drivers}. In collaboration with the \textit{Pacific Northwest Laboratory} (PNL) and \textit{General Atomic Company} (GA), they developed the \textit{LLL/PNL Mirror Hybrid} in 1974 \cite{wolkenhauer1974conceptual}, the \textit{LLL/GA Standard Mirror Hybrid Reactor} in 1978 \cite{bender1978reference}, and the \textit{LLL/GA Tandem Mirror Hybrid Reactor} in 1980 \cite{moir1979tandem}. However, these concepts were rapidly abandoned, as magnetic mirrors failed to provide adequate confinement (as exposed in Section \ref{sec2}).\\  

The company \textit{Westinghouse Electric Corporation} developed several symbiotic reactor designs for the production of fissile fuel using magnetic confinement with tokamaks. Notable examples include the \textit{Westinghouse Tokamak Hybrid Breeder} (1977) \cite{schultz1981gas} and the \textit{Westinghouse Commercial Tokamak Hybrid Reactor} (1978) \cite{kelly1978preliminary}, referred to as F4 (Fusion-Fission-Fuel-Factory) \cite{de2010tercera}. Fusion experiments in subsequent years indicated that several decades remained before the commercial viability of a reactor could be achieved. In this context, hybrid systems were considered a means to accelerate market introduction, but their inability to compete energetically with established and advanced fission reactors led to their marginalisation. Continued delays in achieving \textit{breakeven} revived interest in the hybrid option in 2009, with a greater focus on their augean aspect due to opposition to projects such as the Yucca Mountain nuclear waste repository (Nevada, United States) \cite{gerstner2009nuclear}. Simultaneously, in 2008, the \textit{Laser Inertial Fusion Energy} (LIFE) project was initiated at LLNL, an ICF reactor capable of operating as a hybrid system thanks to a fission-multiplicative blanket \cite{moir2014fusion}. However, programme performance fell significantly below predictions, leading to its cancellation in 2013 alongside substantial criticism, summarised by the statement of Robert McCrory; Director of the Laboratory for Laser Energetics in 2014: \textit{In my opinion, the overpromising and overselling of LIFE did a disservice to Lawrence Livermore Laboratory} \cite{kramer2014livermore}.\\  

Currently, the role of hybrid reactors for energy production and the transmutation of hazardous elements is being reconsidered, with an increasing number of studies in recent years. Some of them include confirmation of the safe operation of hybrid reactors with DT fusion plasmas \cite{bedenko2022fusion}, support for the construction of small hybrid reactors based on energy modelling \cite{bedenko2023fusion}, and comparison of the transmutation rates and fissile fuel production in tokamak- and ICF-based hybrid systems \cite{velasquez2016fusion}. Meanwhile, the production of fissile fuel remains an active area of research in Russia, as exemplified by the recent 2026 study proposing fusion neutron sources as a platform for the experimental development of hybrid reactors for the production of $^{239}\mathrm{Pu}$ and $^{233}\mathrm{U}$ from $^{238}\mathrm{U}$- and $^{232}\mathrm{Th}$-based blankets~\cite{kaplienko2026fusion}. Some of the recent research lines and advances related to hybrid concepts are briefly outlined in the following section.

\section{Recent Developments in Nuclear Fusion}
\label{sec4}
The previous sections have presented the main approaches for achieving controlled nuclear fusion. Along with their historical development, a theoretical framework has been established to understand the challenges and progress made in recent years within this field. This section therefore summarises some of the most recent technical and scientific advancements, alongside an overview of the current main research directions in controlled nuclear fusion.\\

\subsection{Status of Magnetic Confinement Fusion}
Magnetic confinement fusion reactors, particularly tokamaks, are composed of numerous and diverse components. Consequently, the challenges associated with achieving controlled magnetic fusion are equally varied, encompassing multiple areas of expertise and making research in this field highly interdisciplinary. Current research directions in MCF focus on plasma control and the mitigation of magnetohydrodynamic instabilities, the design of the chamber lining; particularly the breeding blanket, and the optimisation of superconducting materials for magnetic coils.\\

\subsubsection{Plasma Control and Instability Mitigation}
The dynamic nature of plasma and the extreme conditions to which it is subjected make it prone to instabilities that disturb its confinement. These can manifest in various forms, such as turbulence or the formation of structures known as magnetic islands (regions where magnetic field lines reconnect, forming closed loops). Instabilities lead to heat and particle losses from the plasma, resulting not only in reduced reactor efficiency but also in potential damage to the device \cite{ongena2016magnetic}. A sudden loss of stability due to the interaction of multiple magnetic islands can produce the so-called \textit{tokamak disruption}, a catastrophic event in which thermal insulation is lost within microseconds. This causes the toroidal current in the plasma to vanish, as it can no longer be sustained due to the sharp increase in electrical resistance associated with the temperature drop. Stellarators, on the other hand, do not experience such disruptions because of the absence of toroidal current in the plasma, which represents a major conceptual advantage \cite{ongena2016magnetic}.\\

Magnetohydrodynamic stability is essential for tokamak operation, requiring a proper density and temperature profile within the plasma. In present-day experiments, the heating and current-drive systems employed can also be used for this purpose \cite{maraschek2012control}. However, in future reactors, control through these auxiliary systems will be much less effective due to the self-sustained heating provided by alpha particles. Nonetheless, significant progress has been achieved in the active control of instabilities by using external coils or localised current drive to counteract their growth \cite{de2019plasma}.\\

In addition, artificial intelligence (AI) and machine learning techniques have advanced rapidly and are increasingly being explored. One example was reported in 2019, when an AI system was trained using data collected from several tokamaks (including JET), enabling it to identify data patterns indicating the onset of plasma instabilities. Through retrospective learning, the system later achieved the ability to detect the generation of instabilities with a one-second anticipation margin and an accuracy of 80\%, which increased to 98\% for a 30-millisecond margin \cite{kates2019predicting}. In 2022, active plasma control using AI was implemented in the \textit{Tokamak à Configuration Variable}, a small-scale reactor located in Switzerland. After being trained through simulations, the system was deployed to control the actual reactor, yielding satisfactory results \cite{degrave2022magnetic}. In 2023, a different approach was tested in the \textit{Large Helical Device} stellarator in Japan (the second largest stellarator in the world) using a digital twin, a virtual representation of the plasma that was continuously updated with real-time observations. Ensemble forecasting was then used to account for uncertainties in the plasma state and predict its subsequent evolution \cite{morishita2024first}. In 2026, machine-learning-based predictors and controllers were successfully integrated into the real-time plasma control system of the DIII-D tokamak, enabling their experimental application to a range of plasma control tasks \cite{rothstein2026enabling}.\\

Although none of these examples involved controlling plasma in a net-energy-producing fusion reactor, their implementation in such environments is expected to be realised in the coming years. Moreover, a progressive shift from using AI primarily for instability prediction toward its direct integration into plasma control systems is expected too.\\

\subsubsection{In-Vessel Materials}
One of the most critical processes in MCF reactors is the interaction of the plasma with the containment vessel walls. Approximately 80\% of the energy generated in DT fusion reactions escapes as 14.1~MeV neutrons (see Eq. (\ref{eq:DT})), whose lack of electric charge makes their redirection through magnetic fields impossible. The chamber lining is therefore subjected to intense bombardment by high-energy neutrons, requiring materials that, in addition to fulfilling their main functions, withstand extreme temperatures and prolonged irradiation, limit tritium retention and efficiently dissipate heat for recovery through the external cooling circuit.\\

Research into innovative materials therefore plays a crucial role in fusion development, with ongoing efforts focusing on their characterisation, modelling, and experimental testing to identify the most suitable ones for each reactor component. These efforts are supported by dedicated experimental facilities that complement major fusion programmes, including smaller-scale devices such as magnetic mirrors \cite{oh2024development}, which provide additional platforms for investigating material behaviour under fusion-relevant conditions.\\

The breeding blanket is the most complex component of the lining of MCF reactors, as its design involves the coupled study of neutronics, tritium production and transport, heat and mass transfer, and magnetohydrodynamics. Neutron interactions with breeder materials are particularly important. As described by Eqs. (\ref{eq:Lithium1}) and (\ref{eq:lithium2}), both $^{6}\mathrm{Li}$ and $^{7}\mathrm{Li}$ contribute to tritium production, although the former exhibits a large neutron-capture cross-section at low neutron energies, whereas the latter contributes more at higher energies. Since $^{6}\mathrm{Li}$ and $^{7}\mathrm{Li}$ account respectively for 7.6\% and 92.4\% of naturally occurring lithium, enrichment strategies and optimisation of the $^{6}\mathrm{Li}/^{7}\mathrm{Li}$ ratio are important considerations in blanket designs \cite{rubel2019fusion}. The spatial distribution of the two isotopes can also influence breeding performance, although tailoring their distribution is more readily achievable in solid breeder configurations than in liquid systems, where the isotopes are intrinsically mixed.\\

To maximise tritium breeding, blanket designs can incorporate neutron multipliers, which increase the number of neutrons available for subsequent interactions with lithium. Beryllium serves this purpose although its use is primarily considered for the first wall, as discussed later in this section. Within the breeding blanket itself, lead is an alternative multiplier \cite{rubel2019fusion}. Examples of such reactions include:\begin{align}
n+{}^{9}\mathrm{Be} &\!\rightarrow\! 2\alpha+2n, && Q=-1.57\,\text{MeV}
\label{eq:beryllium}\\
n+{}^{208}\mathrm{Pb} &\!\rightarrow\! ^{207}\mathrm{Pb}+2n, && Q=-7.37\,\text{MeV}
\label{eq:lead}
\end{align} 

Several blanket concepts are currently under development, employing different combinations of breeder materials, neutron multipliers, coolants, and structural materials. Among the most relevant configurations are those considered for testing in ITER, including a liquid lead–lithium (Pb–Li) alloy, two ceramic modules, and one composed of a ceramic pebble bed; all cooled either by water or helium \cite{ITERtritium}. The choice between these concepts involves a complex balance between tritium breeding performance, thermal management, material compatibility, neutron transport, and tritium extraction. The liquid Pb–Li alloy stands out as the most promising alternative, as lithium acts as the tritium breeder while lead contributes to neutron economy.\\

However, several challenges remain in breeding blanket designs; including corrosion, tritium transport and extraction, and the influence of magnetic fields on liquid-metal flow. These issues have motivated extensive research combining numerical simulations and experimental investigations. Examples of such work include computational studies of tritium transport phenomena in liquid-metal blankets \cite{candido2018tritium} or the effects of magnetohydrodynamic flow on heat and mass transfer \cite{smolentsev2023modeling, zhang2025impact}. Complementary experimental research includes the CLIPPER project (\textit{Ciemat LIthium-lead loop for Permeation exPERiments}), developed at CIEMAT (\textit{Centro de Investigaciones Energéticas, Medioambientales y Tecnológicas}) in Spain to investigate permeation phenomena in liquid Pb–Li systems \cite{garcinuno2019ciemat}.\\

Regarding the divertor, tungsten is considered the main candidate material due to its high thermal conductivity, elevated melting point, and low temperature retention. However, studies indicate that progressive damage caused by neutron irradiation cannot be neglected \cite{alba2022materials}. For this reason, modifications such as alloying or the inclusion of secondary phases are being explored, with diamond doping standing out as a particularly interesting approach. Its sp$^3$ structure provides low tritium retention while maintaining excellent thermal properties. Nevertheless, due to its high cost, efforts are being made to develop diamond-like carbon (DLC) as a substitute \cite{alba2022materials}. A study in Spain has also suggested the potential use of liquid lithium–tin (Li–Sn) alloys \cite{tabares2017experimental}.\\

Concerning the first wall, the most commonly used material —and the one selected for ITER— is beryllium, as mentioned earlier. This choice has accelerated research into its properties under fusion conditions. Beryllium was selected for its good thermal conductivity, its ability to absorb oxygen (thus helping maintain plasma purity), its neutron multiplication capacity, and its low atomic number, which minimises radiation losses from sputtered atoms, as these scale with $Z^2$. However, its relatively low melting point (1278~°C) and high toxicity have prompted the search for alternative materials, with beryllides (intermetallic beryllium compounds) such as Be$_{12}$Ti, Be$_{12}$V, and Be$_{12}$Zr emerging as promising candidates. Preliminary studies highlight the former as the most favourable option due to its lower tritium retention and higher melting point \cite{alba2022materials}.\\  

Structural materials must also be developed to their full potential. In addition to high mechanical strength, they must exhibit low activation (low rates of transmutation, ionisation/excitation, and atomic displacement). The main candidates, in order of relevance, include low-activation ferritic–martensitic steels (EUROFER and F82H), silicon carbide, and vanadium alloys \cite{alba2022materials}.\\

\begin{figure}[pos=!htbp]  
    \centering    \includegraphics[width=\columnwidth]{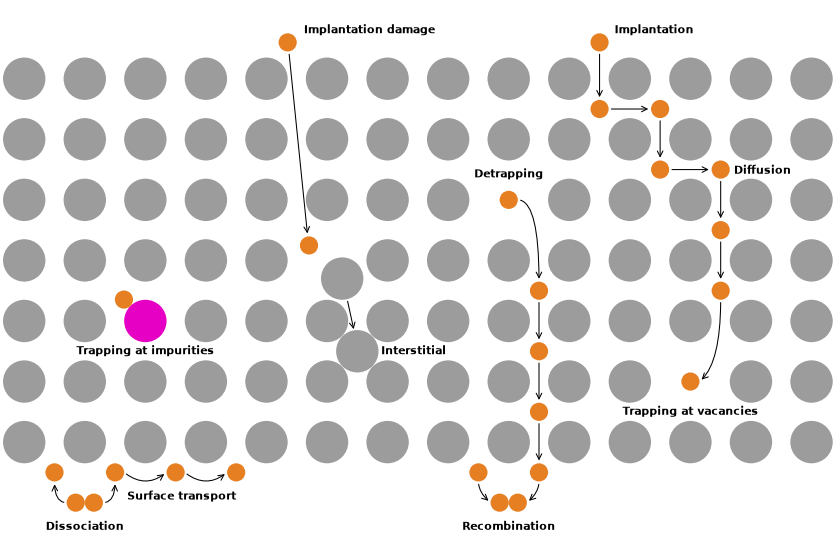}
    \caption{Schematic representation of hydrogen transport mechanisms in metals. Orange dots represent hydrogen atoms, grey ones the metal lattice, and magenta ones impurities. The processes are depicted to highlight their relevance to tritium retention and material performance in plasma-facing components of fusion reactors.}
    \label{fig:latticeHretention}
\end{figure}

Finally, given its relevance to the performance of all major MCF reactor components, hydrogen transport warrants brief consideration. In plasma-facing components, hydrogen isotopes can penetrate the material and become trapped, potentially complicating fuel recovery \cite{li2020review, xu2020transport}. In the breeding blanket, where tritium is generated, its efficient extraction is essential to minimise retention and ensure fuel availability for sustained reactor operation. In structural materials, hydrogen uptake can lead to embrittlement and degradation of mechanical properties, while permeation through metallic components can result in tritium migration into surrounding systems \cite{montupet2021permeation, chen2021deuterium}. These effects arise from interconnected transport mechanisms, including diffusion, trapping, and surface and interface processes, as schematically illustrated in Fig.\ref{fig:latticeHretention}. Their implications have made hydrogen transport an important and increasingly active area of fusion materials research too \cite{ricapito2024tritium}.\\

\subsubsection{Superconducting Materials for Magnetic Coils}
In the early stages, magnetic fusion reactors employed coils made of conventional conductors (usually copper), but none of these devices achieved adequate confinement. In 1978, fusion and superconductivity research were finally combined with the inclusion of the NbTi superconductor in the toroidal coils of the T-7 tokamak at the Kurchatov Institute \cite{smirnov2009tokamak}. The subsequent discovery of high-temperature superconductors (HTS) in the 1980s then marked a true turning point for the application of these materials in fusion technology. Although their incorporation was not immediate, their performance positioned them as the primary candidates for generating the intense magnetic fields required in the following decades. Today, superconductors are considered the only viable option capable of meeting the extreme confinement requirements of plasma in MCF \cite{wang2023current}.\\  

Low-temperature superconductors (LTS), such as NbTi and Nb$_3$Sn, are currently the most widely used due to their lower cost and higher availability, partially driven by the demand generated by ITER \cite{ITERmagnets}. However, future magnetic fusion devices will require the use of HTS capable of generating stronger magnetic fields without the need for such extreme cooling. This allows the use of liquid nitrogen as a refrigerant instead of the more expensive and difficult-to-handle supercritical helium, thus reducing the cost of cryogenic systems \cite{wang2023current, haack2025superconductivity}. Several public and private projects have already designed and investigated HTS materials for magnetic fusion applications, notably Bi$_2$Sr$_2$CaCu$_2$O$_{8-\delta}$ and Bi$_2$Sr$_2$Ca$_2$Cu$_3$O$_{10-\delta}$ (BSCCO), as well as REBa$_2$Cu$_3$O$_{7-\delta}$ (REBCO), where RE represents rare-earth elements such as Y, Gd, and Nd —the first being preferred due to its lower neutron cross-section. The former compound (Bi-2212) can be drawn into round wires, making it highly suitable for use in coils, while the second one (Bi-2223) has already been employed in ITER tapes \cite{huang2018magnetic}. Likewise, REBCO wires are currently supplied by companies such as \textit{Bruker}, \textit{AMSC}, \textit{Fujikura}, and \textit{SuperOX}, increasing their commercial availability \cite{haack2025superconductivity}. \textit{Commonwealth Fusion Systems} (founded in 2018 in the United States) has begun constructing the SPARC project, a compact tokamak employing YBCO magnets \cite{creely2020overview}. Meanwhile, the British private company \textit{Tokamak Energy} is building a magnetic coil system using REBCO \cite{haack2025superconductivity}. For future devices such as DEMO and CFETR (\textit{China Fusion Engineering Test Reactor}), an intermediate alternative is also being considered, consisting of electromagnets combining HTS and LTS to benefit from the stronger fields generated by the former while balancing cost with the latter \cite{mitchell2021superconductors}. Nb$_3$Al is also being explored as a promising LTS material due to its superior mechanical properties compared to Nb$_3$Sn \cite{pan2015manufacture}.\\

Current research on superconducting magnets for fusion therefore addresses multiple challenges, notably the mechanical difficulties in manufacturing due to the high brittleness of many superconducting materials, which are ceramic. This is compounded by the lack of low-cost and readily available options. Nevertheless, the demand expected from demonstration plants and the competition among suppliers are anticipated to reduce the cost of superconductors in the future \cite{haack2025superconductivity}.\\

\subsection{Status of Inertial Confinement Fusion}
Current progress in inertial confinement fusion focuses on improving every aspect of the compression process to achieve the highest quality implosions possible. This involves exploring different \textit{hohlraum} geometries and optimising details such as the filling of cryogenic targets or their support within the \textit{hohlraum}. Additionally, the use of algorithms to predict the implosion dynamics and analyse post-experiment data proves highly valuable.\\

\subsubsection{Alternative \textit{Hohlraum} Designs}
As the plasma generated from the \textit{hohlraum} expands into the cavity, it eventually reaches a critical density above which laser beams can no longer propagate through it. Consequently, the time over which the \textit{hohlraum} can effectively generate the radiation field required to compress the capsule is limited. Moreover, in typical cylindrical \textit{hohlraums}, the expanding plasma begins to interfere with the innermost laser beams, absorbing their energy and preventing them from reaching the equatorial wall. This restricts control over the symmetry of the implosion, as the energy cannot be adequately transported to the centre of the \textit{hohlraum}. To slow down this plasma expansion, the cavity is usually filled with helium, which extends the effective operation time of the \textit{hohlraum}, although it does not completely eliminate the limitation.\\

Several methods are currently being investigated to overcome this issue. One approach involves employing exotic cavity geometries, which have been extensively explored in recent years. Some of these include prolate spheroidal (rugby-ball-shaped) \textit{hohlraums} \cite{vandenboomgaerde2007prolate}, tetrahedral \textit{hohlraums} \cite{jing2017preliminary}, and triaxial cylindrical \textit{hohlraums} \cite{kuang2016novel}. In 2018 and 2019, two innovative geometric designs known as the \textit{I-raum} and the \textit{frustraum} were introduced \cite{robey2018raum, amendt2019ultra}. The former consists of an I-shaped cavity with a larger radius at the poles of the cylinder than at the equator, while the latter is composed of two truncated cones joined at their bases. Experimental results obtained in 2020 using \textit{frustraums} have encouraged further exploration of this geometry \cite{NIFFrustraum}. The development of octahedral cavity designs in 2021 also yielded promising outcomes, drawing attention from the fusion research community toward this configuration \cite{lan2022dream}.\\

Another alternative to mitigate the premature absorption of the inner laser beams is to reduce the density of the \textit{hohlraum} wall, so that the plasma formed is correspondingly less dense and; therefore, less opaque to the laser radiation. This density reduction also decreases absorption losses. Different fabrication methods for low-density \textit{hohlraums} have been proposed, among which the use of foam-coated linings stands out \cite{moore}. The success of these advanced \textit{hohlraum} concepts also enables the use of larger thermonuclear targets, allowing the \textit{hohlraum} to couple more energy to the capsule and thus achieving higher fusion gains \cite{moore}.\\

\subsubsection{Filling and Support of Cryogenic Targets}
The gaseous fuel at the centre of cryogenic targets is injected through a micrometric borosilicate tube (typically 10~$\mu$m in diameter and 2~$\mu$m thick), which is inserted through a laser-drilled hole in the ablator wall. Since the earliest experiments at the \textit{National Ignition Facility}, this fill tube has raised concerns regarding its potential to induce asymmetries in the implosion. Consequently, beginning in 2017, experiments were conducted using smaller tubes (5~$\mu$m in diameter), which resulted in improved fusion performance. Simulations suggest that simply orienting the injection at an angle rather than perpendicular to the surface could further reduce these perturbations, although this remains to be confirmed experimentally \cite{weber2020mixing}. The images provided in \cite{weber2020mixing} are recommended for a clearer visual understanding of this effect.\\ 

The fine mesh that supports the pellet at the centre of the \textit{hohlraum} in the indirect-drive approach of ICF is also one of the components that most significantly contributes to implosion degradation. Initially, it was believed that this supporting membrane detached tangentially from the capsule. However, by absorbing X-rays, it expands radially and interacts with the capsule during compression. This interaction seeds a perturbation that is progressively amplified by Rayleigh–Taylor instabilities, ultimately leading to an asymmetric implosion \cite{hammel2016simulations}. The evolution of this process can be clearly seen in the high-resolution simulation presented in \cite{weber2017improving}, which provides a particularly illustrative visualisation of how the expanding tent perturbation interacts with the ablation front and progressively degrades the implosion. Therefore, new methods for supporting the capsule inside the \textit{hohlraum} are currently being developed.\\

One proposed solution is to retain the same membrane but coat the capsule with a thin layer of low-density foam (for instance, 30~mg/cm$^3$ SiO$_2$ foams have already been tested), preventing direct contact between the mesh and the target. This foam is transparent to X-rays and has a density such that ablation of the capsule begins before the expansion of the membrane and the shock wave within the foam can reach the target. Another and more promising option is to use the fill tube itself to support the capsule, making the micrometric tube the only element in direct contact with the target \cite{weber2017improving}.\\

\subsubsection{Implosion Prediction and Retrospective Analysis}
With a limited number of implosions carried out each year to test different experimental designs at NIF and other ICF installations, computational modelling has become an essential tool for selecting the most effective configurations. The use of computer models to simulate the implosion process has been present since the conception of inertial confinement fusion, with LASNEX being the first computational code developed to explore laser compression and serving as the foundation for today’s high-resolution 3D simulation codes \cite{Thomascomputing}. Due to the complexity of the implosion process, these codes must make simplifying assumptions, which inherently separate the simulations from reality. Over time, however, experimental data from past campaigns have been incorporated to allow predictions to be based not only on theoretical modelling but also on retrospective experimental analysis. In recent years, there has been growing interest in the implementation of machine learning and AI for optical defect detection, innovative target design, data analysis, and performance prediction.\\  

The main code currently used in ICF research is known as HYDRA, which incorporates decades of accumulated knowledge about target physics to perform 3D implosion simulations, modelling up to a hundred parameters for each target (capsule dimensions and thickness, ablator surface smoothness, fill-tube diameter, and more). In 2019 and 2020, HYDRA simulations provided a clearer understanding of the sources of implosion asymmetry, showing that several of them acted in concert to limit performance and prevent ignition and that addressing them individually would not necessarily produce a measurable improvement \cite{Thomascomputing}.\\ 

Although the use of machine learning in the field of ICF is relatively recent, it is proving capable of accelerating data analysis and performance optimisation. In 2021, a corrective transformation approach based on data from previous experiments was introduced to ensure that NIF experimental predictions were consistent with observations. This strategy successfully predicted several key quantities in subsequent experiments with an error of less than 10\% \cite{humbird2021cognitive}. That same year, machine learning algorithms —specifically random forest models— were employed to predict the outcomes of ICF experiments, achieving coefficients of determination ($R^2$) as high as 0.9 for quantities such as stagnation time. Incorporating target designs from multiple NIF campaigns into the model enabled the identification of the design parameters with the strongest influence on experimental results \cite{nakhleh2021exploring}. In late 2024, \textit{El Capitán} was deployed at LLNL, succeeding \textit{Sierra} as the laboratory’s most powerful supercomputer. With substantially greater computational capabilities than its predecessor, \textit{El Capitán} enables more computationally demanding simulations, providing deeper insights into the physics underlying ICF experiments.\\

Ultimately, the convergence of experimental and computational advances in ICF is exemplified by the most significant milestone to date: the target gain of 4.13 at NIF in April 2025 \cite{clark2026improved}. Insights from high-resolution simulations and previous trials helped identify a design modification that contributed to this record performance (replacing a conventional uniform tungsten-dopant layer with a continuous, ramped profile in high-density carbon capsules), underscoring the essential role of computational analysis in both the preparation and execution of ICF campaigns.\\

\subsection{Status of Alternative Approaches}
The development of fusion-fission hybrid systems has been actively discussed in conferences \cite{Pizzuto2016}, publications, and within coordinated projects by the \textit{International Atomic Energy Agency} (IAEA) \cite{Barbarino2019}, emerging as an attractive intermediate step toward pure fusion reactors and noted for their symbiotic and augean aspects. Consequently, projects and studies on hybrid reactors are becoming increasingly numerous. Notable examples include proposals for hybrid stellarators \cite{moiseenko2023stellarator}, the development of simulations for small hybrid reactors to assess their effectiveness in reducing actinide radiotoxicity through transmutation \cite{marques2024neutronic}, and the several studies mentioned at the end of Section \ref{sec3}, highlighting the confirmation of the operational safety of such reactors \cite{bedenko2022fusion}. Furthermore, the most recent advances in MCF and ICF are also applicable to hybrid reactors, as these systems utilise \textit{drivers} virtually identical to those employed in pure fusion contexts.\\

Alternative fusion approaches are also being explored. For instance, there is ongoing interest from the company \textit{Zap Energy} in developing a commercial Z-pinch fusion reactor \cite{levitt2023zap}, the advanced design of new targets for the fast ignition approach in ICF \cite{sefkow2024directly}, and the emergence of various corporations focused on magneto-inertial confinement plants, such as \textit{Magneto-Inertial Fusion Technologies Inc.}, \textit{Sorlox}, and \textit{Tri Alpha Energy} \cite{ryzhkov2023magneto}.\\

\section{State of the Art and Future Perspectives}
\label{sec5}
This final section builds upon the perspective provided by the preceding review to examine the current status of fusion energy and the forecasts regarding its development, including a discussion on the potential impact that the introduction of fusion reactors may have on society.\\

\subsection{Path Toward Commercial Fusion}
Despite the major milestones achieved in both magnetic and inertial confinement fusion outlined in previous sections, commercial fusion remains a long-term objective. Although these achievements may suggest the imminent arrival of commercial reactors, the history of nuclear fusion has shown a tendency to be overly optimistic regarding timelines, a situation that continues today, especially in MCF. As early as 2020, ITER leaders warned that achieving first plasma by 2025 was not feasible. The discovery of a misalignment in one of the vacuum chambers in 2020 and cracks in one of the water-cooling systems in April 2022, together with supply-chain disruptions caused by the COVID-19 pandemic, further compromised the project schedule. These events ultimately led in 2024 to the adoption of a revised baseline, with first plasma now expected around 2035 \cite{kramer2023iter}. Moreover, although ITER's spokesperson Laban Coblentz stated in 2022 that \textit{ITER is a child of the Cold War and is deliberately nonaligned} \cite{stone2022science}, tensions between Russia and the West arising from the Russia–Ukraine war have already contributed to delays in the delivery of key components, partly due to disruptions in supply chains \cite{russiaukrainewardelays}.\\

\begin{figure*}[pos=!htbp]  
    \centering    \includegraphics[width=0.89\textwidth]{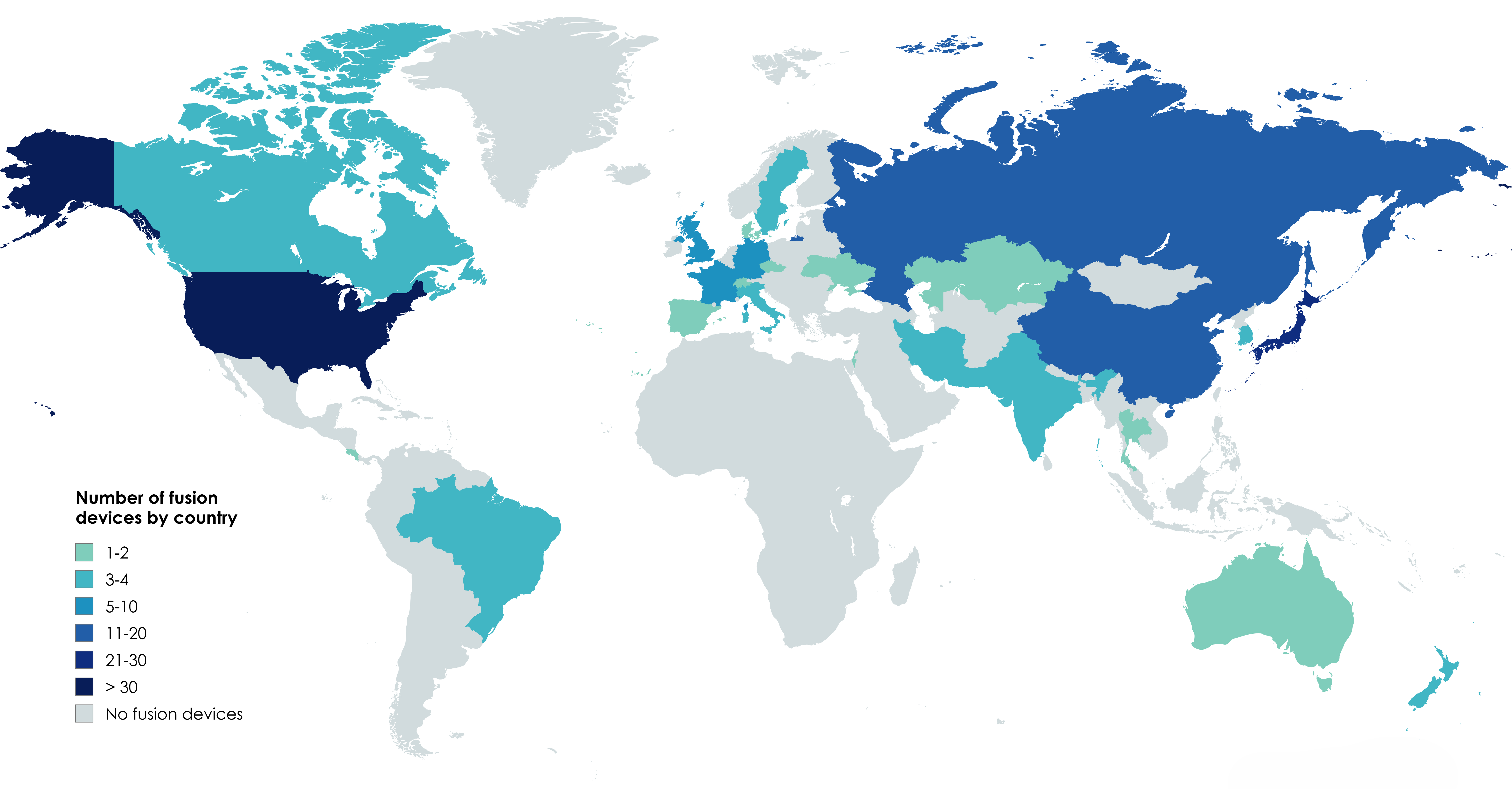}
    \caption{Number of fusion devices per country. 59\% of the reported devices are operational, 10\% are under construction, and 31\% are planned. Data as of December 2026. Source: Fusion Facility Database (FFDB), International Atomic Energy Agency \cite{fusionmapIAEA}.}
    \label{fusionmap}
\end{figure*}

Nevertheless, the situation should not be interpreted as discouraging. The worldwide fusion research landscape has expanded substantially in recent years and as of December 2026, the IAEA has reported a total of 174 fusion devices, either operational, under construction, or planned, of which 144  (83\%) are experimental designs and 30 (17\%) are demonstration plants. The geographical distribution of these facilities is heterogeneous, as shown in Fig.\ref{fusionmap} where the number of fusion devices per country is shown. The United States ranks first with a total of 50 fusion facilities, followed by Japan with 26, Russia with 16, China with 13, and Germany and the United Kingdom with seven each. Beyond these countries, a large number of nations host smaller numbers of fusion devices, which collectively account for further 55 facilities.This broad international distribution reflects the increasing diversity of national fusion programmes and the continued development of multiple technological approaches. Moreover, the distribution of device concepts also reflects technological diversity. Tokamaks represent the most common configuration, accounting for 45\% of the reported devices, followed by stellarators at 16\%, and laser or inertial confinement systems at 11\%. The remaining 28\% correspond to alternative concepts \cite{fusionmapIAEA}.\\

This diversification has been accompanied by a significant change in the structure of the fusion industry, with private-sector involvement increasing rapidly in recent years. As of December 2026, 64\% of the reported fusion devices were associated with public funding, while the remaining 36\% involved private funding \cite{fusionmapIAEA}. Thus, publicly supported devices remain predominant in terms of number; however, this distribution does not reflect the relative magnitude of capital invested. The \textit{Global Fusion Industry 2026 report} \cite{FIA2026}, published by the Fusion Industry Association, provides an overview of the current fusion industry based on 56 companies. According to the report, these companies raised \$4.5B  during the twelve months preceding the survey, representing a $\sim$70\% increase compared with the previous year. In addition, the surge in private investment in recent years (particularly in the United States) is reflected in the fact that private sources accounted for \$13.26B of the \$14.24B in total disclosed funding to date, compared with \$0.98B from public sources \cite{FIA2026}. This trend has been partly driven by the emergence of fusion-related companies inspired by large projects \cite{hsu2023us, FIA2026}. \\

\begin{figure}[pos=!htbp]  
    \centering    \includegraphics[width=0.96\columnwidth]{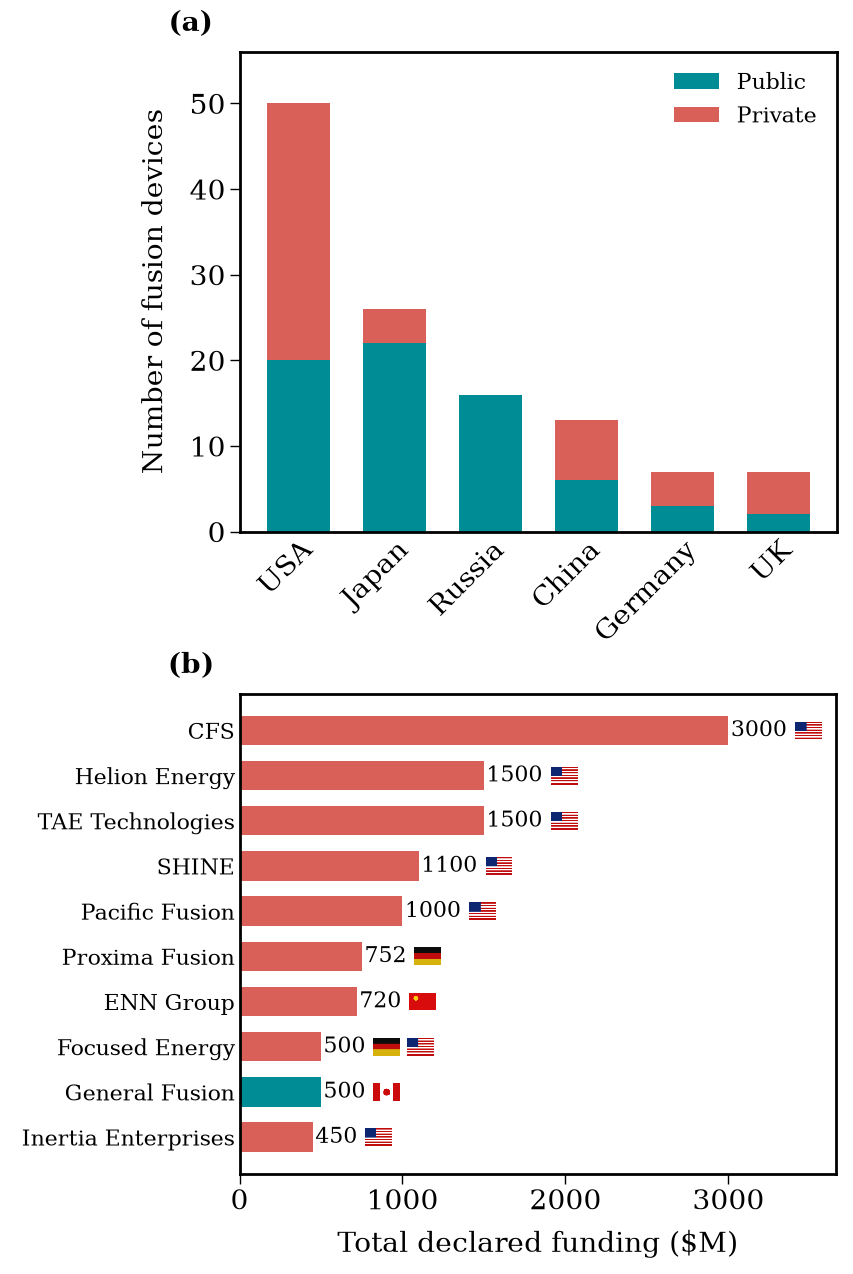}
    \caption{\textbf{(a)} Number of fusion devices across the leading countries in the sector, categorised by funding type (data adapted from \cite{fusionmapIAEA}). \textbf{(b)} Total declared funding for top leading fusion companies, with headquarters' country flags indicated (data adapted from \cite{FIA2026}).}
    \label{fig:countryinvestment}
\end{figure}

The distribution of public and private participation varies between countries too, as illustrated in Fig.\ref{fig:countryinvestment}. The United States has the strongest involvement of private funding, whereas Russia represents the opposite extreme, with all of its reported devices associated with public financing. In other countries, public and private participation is more balanced, although the relative contribution of each sector varies. Fig.\ref{fig:countryinvestment} also presents the total declared funding of individual companies with the largest investments in fusion. These companies are predominantly U.S.-based, and more importantly, almost all of them are entirely privately funded and owned, highlighting the substantial amount of private capital that has entered fusion research and development in recent years. General Fusion is the only exception, having transitioned from private ownership to a publicly listed company in July 2026. This transition reflects the increasing maturity and diversification of the private fusion sector, with companies beginning to access public capital markets as the scales of their activities grow.\\

Despite this growing private involvement, the development of fusion continues to rely heavily on public programmes, particularly for large-scale infrastructure and long-term research activities. Apart from ITER, a relevant example is provided by DEMO, whose pre-conceptual phase began in 2014 and whose conceptual design is scheduled for completion in 2027 \cite{mohamed2024global}. Complementing the development of DEMO, the construction of IFMIF-DONES (International Fusion Materials Irradiation Facility – DEMO Oriented NEutron Source) in Granada, Spain, represents one of the most relevant international public fusion initiatives currently underway, involving several European countries and Japan \cite{qiu2024overview, FUSION4ENERGYDONES}. Its construction began in 2023 and is expected to become operational by 2034, with the mission of providing a high-energy neutron source with sufficient intensity and irradiation volume to \cite{bernardi2022ifmif}:

\begin{enumerate}[left=0pt]
    \item Evaluate materials and their response to high-energy neutron irradiation for the safe design, construction, and operation of DEMO.
    \item Generate a database for comparing the behaviour of irradiated materials, which may include results obtained from other facilities such as fission reactors.
\end{enumerate}

\noindent To achieve this, the facility will operate two accelerators that bombard deuterons onto a flowing liquid lithium curtain. Nuclear reactions between the deuterium and lithium nuclei produce neutrons with energies of 15–20 MeV, which are then used to replicate the irradiation conditions expected for DEMO’s first wall \cite{krolas2021ifmif}.\\

Beyond these large international projects, the strategies of the countries playing the most prominent roles in fusion development are also worth examining, as their programmes differ in terms of priorities, timescales, and, as discussed above, the balance between public and private involvement.\\

The United States aims to have a pilot fusion plant in the 2040s and has set a target for net-zero emissions by 2050. It has the largest number of fusion devices globally, twelve of which are intended as demonstration plants. While the U.S. continues research in ICF, given recent advancements it is also pursuing MCF projects such as SPARC, whose construction began in mid-2021 and it is expected to generate a fusion power of 140 MW, with a gain of \(Q \approx 11\) \cite{fusionmapIAEA, mohamed2024global}.\\

Japan has maintained a predominantly MCF-based programme, and counts with twelve tokamaks, the largest number of such devices worldwide. In 2021, Japan established its National Fusion Policy to accelerate fusion development and aims to complete the construction of JA-DEMO, a demonstration tokamak intended to generate plant-scale energy, in the 2040s \cite{mohamed2024global, ITER2024}.\\

In China, most fusion devices are tokamaks too, with CFETR planned as a demonstration plant by the Chinese Consortium. Its design phase concluded in 2020, and construction is expected to be completed by 2040 \cite{ITER2024}.\\ 

The United Kingdom concluded the operational phase of JET in 2023, the same year in which the government announced the creation of UK \textit{Industrial Fusion Solutions Ltd.} for the construction of the \textit{Spherical Tokamak for Energy Production} (STEP), which is expected to begin operation in 2040 \cite{mohamed2024global}.\\

Russia presents a substantially different approach compared to other nations, characterised by the dominant role of the state in fusion development and a particular interest in fusion-fission hybrid systems. While the European Union generally restricts hybrid activities to the academic sphere, Russia is actively pursuing the hybrid approach with magnetic confinement \textit{drivers} under the framework of the state-owned Rosatom Corporation. Russia plans to operate a tokamak demonstration plant (DEMO-RF) by 2055 and intends to construct DEMO-FNS, a hybrid reactor designed not only to produce energy but also to serve as a symbiotic or augean system, by 2033. The country is also considering the development of a hybrid reactor with HTS magnets and a liquid-metal first wall and divertor. The \textit{Development of Fusion and Innovative Plasma Technologies} federal project foresees the feasibility of industrial hybrids in Russia by 2050 \cite{mohamed2024global, ITER2024, Kuteev02102020}.\\

Taken together, the expansion of the fusion landscape, the increasing involvement of private capital, the continued development of large publicly funded projects, and the emergence of distinct national strategies indicate a level of activity and diversity that was not present in previous decades. However, these advances do not remove the challenges that remain before fusion can become a commercially viable energy source. The long-standing perception that fusion energy remains thirty years away therefore continues to illustrate the difficulty of predicting its development timescale. However, in 2022, responding to the historical commentary, it was noted that the remaining timeline was effectively reduced to approximately 17.8 years \cite{Takeda}.\\

\subsection{Role on the Global Energy Future}
The growing global presence of the fusion industry presents numerous opportunities for international cooperation, funding investment, and the strategic placement of reactors, particularly as governments begin to compete for the potential benefits of a successful fusion project. However, challenges also arise, such as the absence of clear regulatory mechanisms. The fusion community will need to work collectively to pave the way for compliance with any future regulatory standards related to safety components. While the necessary codes may not yet be fully defined, companies should have plans in place to rapidly incorporate any guidelines during the future commercialisation of fusion energy \cite{davis2023need}. EUROfusion has already established a working group to develop considerations for a regulatory framework tailored to fusion programmes. This group consists of nuclear safety experts from both the fission and fusion fields and evaluates licensing procedures for the safe and lawful operation of fusion power plants. Regulations depend on the legislation of each country, so a common global regulatory framework for future plants is currently not feasible. Nevertheless, similar to current fission plant regulations, harmonised approaches could be implemented to provide consistent levels of protection \cite{elbez2024recommendations}. Moreover, relying solely on climate change policies to achieve commercialisation could leave the fusion community exposed to varying national regulations, potentially complicating implementation \cite{griffiths2022commercialisation}.\\

\noindent Beyond isolated electricity production, commercial fusion reactors could serve several additional roles, including \cite{griffiths2022commercialisation}:\\
\vspace{-0.2cm}
\begin{itemize}[label={\scriptsize\textbullet}, left=0pt, topsep=2pt]
    \item Hydrogen production, water desalination, and district heating.
    \item Job creation and increases in Gross Domestic Product within the energy sector.
    \item High-temperature cogeneration applications: commercial fusion reactors could operate at turbine inlet temperatures exceeding 600 ºC, improving efficiency through higher-temperature heat extraction.\\
\end{itemize}
\vspace{-0.2 cm}
Regardless of these possibilities, for fusion energy to materialise and play a significant role, it must be affordable, socially accepted, and available early. Otherwise, low-emission electricity supply challenges could be addressed first, reducing interest in fusion research. Fusion may ultimately contribute to the global energy supply in a secondary role, for instance by mitigating intermittency issues of renewable energy sources, supporting scenarios where renewables alone cannot achieve full decarbonisation, and/or by finding a niche market \cite{nicholas2021re}.\\

Finally, it is important to highlight how the auditing of projects such as ITER or DEMO underscores their role not only in fusion research but also as geopolitical indicators, particularly among tensed nations such as the United States, China, and Russia \cite{griffiths2022commercialisation}. After this extensive review, it is clear that although fusion energy has the potential to drive its development, its commercialisation will rely heavily on governments and international policies. Depending on the political will, long-term investment strategies, and global commitment, fusion could play only a marginal role or, in the worst case, never become a fully established technology.\\

\section*{Conclusions}
Based on the review presented in this work, several conclusions can be drawn regarding the current status and future prospects of controlled nuclear fusion:

\begin{enumerate}[leftmargin=1.2em]
    \item Political and socioeconomic support is crucial for the advancement of fusion technology. The interest in nuclear fusion can be traced back to World War II, when research was initially stimulated by military objectives. Since then, the performance of fusion reactors has increased rapidly. Although controlled fusion has not yet been achieved as a practical energy source, current projections suggest that the first reactor capable of demonstrating net energy production may be within the next two decades.\\
    
    \item Magnetic and inertial confinement represent the two most extensively investigated and promising approaches in nuclear fusion. Alternative methods additionally contribute to the overall progress in fusion research. Recent increases in confinement times achieved in tokamaks have further reinforced their relevance and potential for practical energy production. Similarly, the ignition milestones reached at the \textit{National Ignition Facility} in recent years provide additional motivation for continued investment in inertial confinement.\\
    
    \item Hybrid reactors are considered transitional systems towards a future dominated by pure fusion reactors. Their augean mode is of particular interest due to the potential for managing radiotoxic waste, providing a bridge between current fission technology and future fusion-based energy systems. Nevertheless, concerns regarding the use of hazardous elements remain a significant factor in assessing their acceptance. Globally, the development of hybrid reactors appears largely confined to academic and theoretical studies. However, Russia continues to explore and invest in constructing operational hybrid systems.\\
 
    \item Numerous ongoing studies and diverse technological developments promise to accelerate the progress of fusion technology in the coming years. In magnetic confinement fusion, key advancements include the control of magnetohydrodynamic instabilities, the optimisation of materials for each component of the reactor and the search for high-critical-temperature superconductors for use in reactor coils. In inertial confinement fusion, efforts to improve compression focus on details such as the use of \textit{hohlraums} with optimised geometries, the support and filling of cryogenic targets and the simulation of implosions to design more effective targets. In both approaches, research is being aided by AI and machine learning, which provide deeper insight into plasma behaviour. Additional progress in magnetic mirrors and other complementary devices further supports these advances.\\
    
    \item Controlled nuclear fusion holds the potential to transform the global energy landscape; however, its large-scale implementation continues to be a long-term objective. Its future role is uncertain: fusion may become a dominant source of energy, remain confined to a niche application, or complement renewable sources. This will depend on the sociopolitical framework, investment strategies, and international collaboration. Although inertial confinement fusion research continues, particularly in the United States, global trends indicate a stronger focus on magnetic confinement approaches, especially tokamaks. It is expected that both public institutions and private companies will increasingly support fusion research and development, accelerating progress as the technology approaches practical viability.
    
\end{enumerate}

\noindent This review includes an extensive bibliography encompassing historical records, declassified military archives, up-to-date scientific research, as well as social, economic, and political analyses. It also references major institutional reports and statements from prominent public figures. Accordingly, the authors hope that this work serves as a valuable and diverse source of information on controlled nuclear fusion, after a long and thorough process of collecting and contrasting data in order to condense it into a coherent article that traces fusion research from its origins to its current state.\\

\section*{Acknowledgements}
G. Cancho-Pérez would like to express his sincere gratitude to all those who supported and encouraged him throughout the development of this work, which marks his first scientific publication.\\

\noindent He also wishes to acknowledge the University of Valladolid, where the initial idea of this study was conceived and developed, for providing the academic environment that made this work possible. Special thanks are extended to Luis E. González for providing valuable references and material that contributed to the preparation of this work.\\  

\noindent Finally, G. Cancho-Pérez would like to thank all those who contributed to the creation and refinement of the figures included in this article.\\

\section*{Declaration of generative AI technologies} During the preparation of this work, the authors used AI technologies to generate illustrative figures. The generated images were reviewed and edited by the authors as necessary. The authors take full responsibility for the content and accuracy of the published article.

\clearpage
\bibliographystyle{elsarticle-num}
\bibliography{references}

\end{document}